\documentclass[letterpaper,twocolumn,10pt]{article}
\usepackage{amsmath,amssymb}
\usepackage{iftex}
\PassOptionsToPackage{hyphens}{url}
\usepackage{hyperref}
\usepackage{usenix}
\ifPDFTeX\else
  \microtypesetup{spacing=false,kerning=false}
\fi
\usepackage{graphicx}
\usepackage{booktabs}
\usepackage{enumitem}
\usepackage{subcaption}
\usepackage{placeins}
\usepackage{etoolbox}
\usepackage{xurl}
\graphicspath{{figures/}}
\hypersetup{
  hidelinks,
  pdftitle={FreeRide: Custody-and-Drain Earth Observation Data Transport over Residual Low Earth Orbit Services}
}
\AtBeginDocument{%
  \setlength{\abovedisplayskip}{4pt plus 1pt minus 1pt}
  \setlength{\belowdisplayskip}{4pt plus 1pt minus 1pt}
  \setlength{\abovedisplayshortskip}{2pt plus 1pt}
  \setlength{\belowdisplayshortskip}{3pt plus 1pt minus 1pt}
}
\apptocmd{\thebibliography}{%
  \setlength{\itemsep}{1pt}
  \setlength{\parsep}{0pt}
}{}{}
\date{}
\title{\Large\bfseries FreeRide: Custody-and-Drain Earth Observation Data Transport over Residual Low Earth Orbit Services}
\author{{\rm Bo Wu\qquad Pengfei Zhou}\\{\rm University of Pittsburgh}}
\makeatletter
\renewcommand{\section}{\@startsection{section}{1}{\z@}%
  {-1.5ex plus -0.2ex minus -0.2ex}{0.6ex plus 0.1ex}%
  {\normalfont\large\bfseries}}
\renewcommand{\subsection}{\@startsection{subsection}{2}{\z@}%
  {-1.2ex plus -0.2ex minus -0.2ex}{0.5ex plus 0.1ex}%
  {\normalfont\large\bfseries}}
\renewcommand{\subsubsection}{\@startsection{subsubsection}{3}{\z@}%
  {-1.0ex plus -0.2ex minus -0.2ex}{0.4ex plus 0.1ex}%
  {\normalfont\normalsize\bfseries}}
\renewcommand{\@maketitle}{%
  \newpage
  \begin{center}
    {\Large\bfseries\@title\par}
    \vskip 0.3em
    {\normalsize\normalfont
      \begin{tabular}[t]{c}\@author\end{tabular}\par}
  \end{center}
  \vskip 0.3em
}
\makeatother

\begin{document}
\maketitle
\begin{abstract}
Future Low Earth Orbit (LEO) communication constellations are increasingly
being studied not only as access networks, but also as routable and
software-defined space-network infrastructures.  This paper studies a
residual-service contract in which a constellation operator admits primary user
traffic first and exposes only preemptible relay and custody opportunities to
secondary Earth observation (EO) applications.  Under this contract, EO data
transport is fundamentally different from ordinary routing: with busy
satellites removed, the remaining substrate is fragmented, unstable, and
often scarce in ground-station egress.  FreeRide is a custody-and-drain
framework for this setting.  It admits EO--communication contacts only when the
serving satellites remain usable over a contact-relevant horizon, represents the
fragmented residual network as geographic forwarding intents, and binds bulk EO
data to stable geographic custody cells rather than to fast-moving satellites.
Urgent data drains immediately through admissible residual or reactivated
paths; bulk data is sharded across transient custodians and drained when
local-time reactivation or ground-station capacity becomes favorable. We evaluate FreeRide using
Starlink ground-station locations/two-line element sets (TLEs), population-derived demand, and EO workload replay. Across 600 source--time pairs, FreeRide improves
mean deadline-aware goodput by 28.94\% over a TinyLEO-based geographic routing baseline.  In
a 100-satellite EO replay with 500~GB/day per satellite, it preserves the raw
EO stream, leaves only 1.14~GB of EO-side backlog per satellite after 24 hours while delivering urgent data with an 8-minute 90th-percentile latency.  The results demonstrate that residual LEO services, if exposed under a conservative operator
contract, can support data-intensive EO delivery without treating it as
ordinary best-effort traffic.
\end{abstract}

\section{Introduction}

Recent Low Earth Orbit (LEO) communication constellations are moving beyond
bent-pipe access toward routable, software-defined space networks enabled by
inter-satellite links (ISLs), programmable payloads, and emerging orbital
edge-computing capabilities~\cite{chaudhry2021laser,jiang2023software_defined_satellite_networks,
seppanen2022software_defined_payload,denby2020orbital,short_mobicom24,tinyleo}.
These capabilities make them attractive not only for broadband access, but also
for secondary space applications that need global relay, temporary storage, and
data logistics.  Earth
observation (EO) is a natural candidate: modern EO constellations generate
large imagery streams, yet many missions still depend on store-and-forward
downlink through sparse or mission-specific ground stations~\cite{L2D2,
10.1145/3570361.3592521,295557}.  This creates hours of delay for data that may
be valuable within minutes, such as wildfire and disaster-response imagery.

However, EO data should not simply be injected into a communication
constellation as ordinary traffic\cite{gorman2025muon}.  Future communication satellites will first
serve their primary users, and demand is structurally uneven across space and
time: population, local time, policy constraints, and ocean/land asymmetry
produce persistent supply--demand mismatch~\cite{tinyleo}.  Our measurements
from Starlink two-line element sets (TLEs)~\cite{Space-Track},
population-derived demand, and public traffic measurements~\cite{cloudflare_radar_as14593}
show the same structure: the residual resource distribution has high
inequality, and individual satellites exhibit sharply different load stability
over time.  We therefore study a conservative
\emph{residual-service contract}: a future operator admits primary traffic first
and exposes only preemptible relay/storage opportunities to EO tenants.  The
goal is not to reproduce one operator's private traffic engineering decisions,
but to evaluate whether public structural signals can support a useful
secondary service under a primary-first contract.

This contract creates a different systems problem from conventional LEO routing.
Once busy satellites are excluded, the EO satellite does not see a complete LEO backbone.  It
sees a residual substrate that is fragmented, time-varying, and often scarce in
ground-station egress.  A visible communication satellite may be geometrically
close but leave the admissible set within seconds; a locally idle satellite may
belong to a fragment with no useful ground exit; and a bulk EO stream may be too
large to wait for a single end-to-end residual path.  Thus, the residual-only
constraint leads to a simple but important conclusion: EO delivery cannot be
treated as greedy direct relay alone.  The network must decide when a residual
contact is safe, where data should be logically placed, and when stored data
should be drained.

\begin{figure}[!tbp]
  \centering
  \includegraphics[trim=0bp 14.4bp 0bp 6.4bp,clip,width=\linewidth]{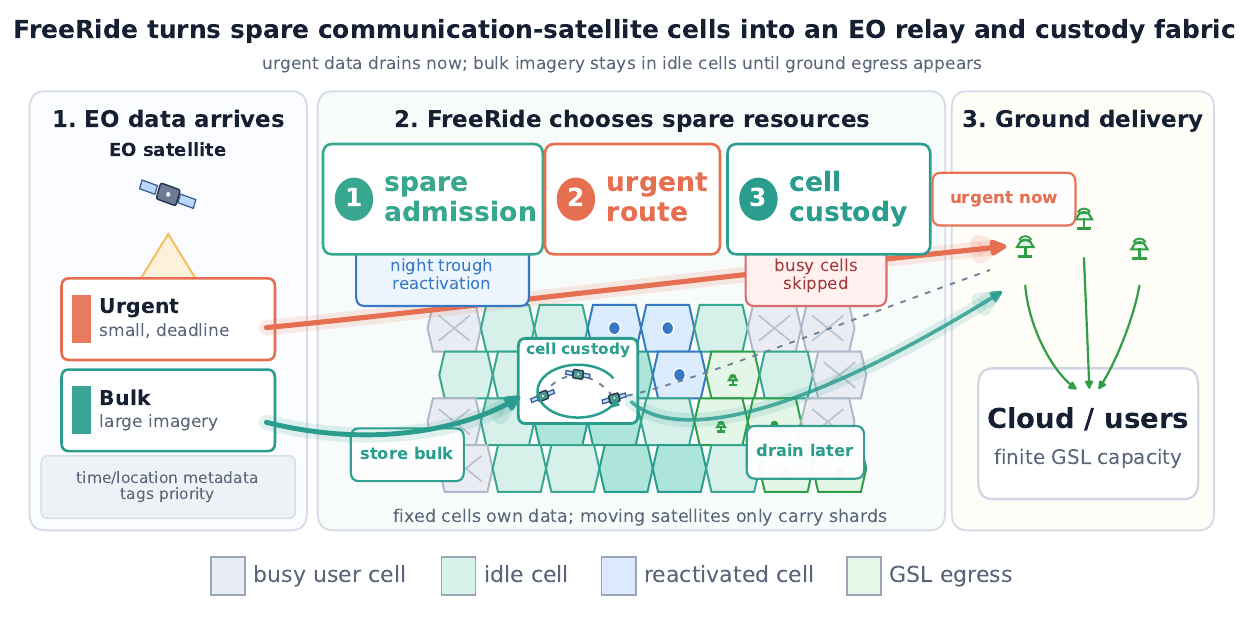}
  \caption{Overview of FreeRide.}
  \label{fig:freeride-overview}
\end{figure}

FreeRide is a custody-and-drain framework for this residual-service setting.
Its central insight is that raw EO data should not be bound to the moving EO
satellite, nor to a single moving communication satellite.  Instead, bulk data
should be bound to a stable geographic custody cell; the physical satellites
inside the cell are only transient custodians that carry shards while they
remain local.  Urgent data is drained immediately through admissible residual
or safely reactivated paths.  Bulk data is admitted into selected low-load cells,
kept alive through local handoff before custodians leave, and drained when
local-time reactivation or ground-station capacity becomes favorable.  This
turns satellite mobility from a global rerouting problem into a local custody
maintenance problem.

Figure~\ref{fig:freeride-overview} summarizes the design.  FreeRide has three
components, each forced by the residual-service constraint rather than added as
an independent module:

\setlist[enumerate]{label=(\arabic*), leftmargin=*, itemsep=1pt, topsep=2pt, parsep=0pt, partopsep=0pt}

\begin{enumerate}
  \item \textbf{Residual admission.}
  FreeRide admits EO--communication contacts only when geometric visibility,
  near-term load stability, reactivation windows, fragment quality, and EO
  backlog make the contact safe and useful under a primary-first service
  contract.

  \item \textbf{Load-aware residual routing.}
  FreeRide routes over the residual topology rather than over the full
  constellation.  It selects geographic multipath intents by jointly considering
  propagation delay, future path persistence, residual-load exposure, and
  fragment/ground-station reachability.

  \item \textbf{Cell-centric custody and priority drain.}
  FreeRide separates urgent and bulk EO data using acquisition metadata.  Urgent
  data is drained immediately; bulk data is sharded across satellites in a
  selected custody cell and later drained through reactivation-aware egress.
\end{enumerate}

Together, these mechanisms show that residual LEO capacity should not be viewed
merely as leftover bandwidth, but as a programmable custody-and-drain substrate
for space data logistics.

We evaluate FreeRide with trace-driven simulations built from real Starlink
TLEs, population-derived demand, reconstructed inter-satellite links and ground-station links (GSL) connectivity, public
traffic rhythm, and EO workload replay, complemented by container-backed custody
emulation. FreeRide proposes operator-controlled residual relay and geographic
custody as a network service for EO data. We evaluate its mechanisms through
public-trace models and container experiments; deployment-wide validation
requires constellation access and operator integration. Across six starts on
three TLE dates, FreeRide improves mean deadline-aware goodput and delivery AUC
by 28.94\% and 27.53\%, respectively, over a TinyLEO-based geographic routing baseline. In
a container-backed cell replay, all 102 measured handoffs complete successfully;
in a wider sweep, allowing one adjacent helper cell raises full-bundle survival
to 97 of 98 candidate cells.  In a 100-satellite EO replay with each satellite
generating 500~GB/day, FreeRide preserves essentially the full raw stream,
leaves only 1.14~GB of EO-side backlog per satellite at the 24-hour generation
boundary, and delivers urgent data with an 8-minute 90th-percentile latency.
Compared with designs that optimize direct EO downlink, expand ground
infrastructure, or send only computed high-priority insights~\cite{
ssu_starlink_space_user,L2D2,295557}, FreeRide occupies a different point in the
design space: a future residual LEO service for data custody and drain.

\section{Residual Capacity Structure in LEO Constellations}
\label{sec:ResidualCapacity}

FreeRide does not attempt to predict the private traffic state of a
specific commercial operator.  Instead, it studies whether a residual service
can be useful under public, structural signals that any future operator-facing
interface could expose or approximate: orbital visibility, population-derived
demand, local-time traffic rhythm, ISL and GSL reachability, and bounded storage and
egress capacity.  This section shows why such a residual service is plausible
but nontrivial: the spare opportunity is real in structure, yet it is uneven,
time-varying, and topologically fragmented.

\begin{figure}[!tbp]
  \centering
  \begin{subfigure}[b]{0.32\linewidth}
    \centering
    \includegraphics[width=\linewidth]{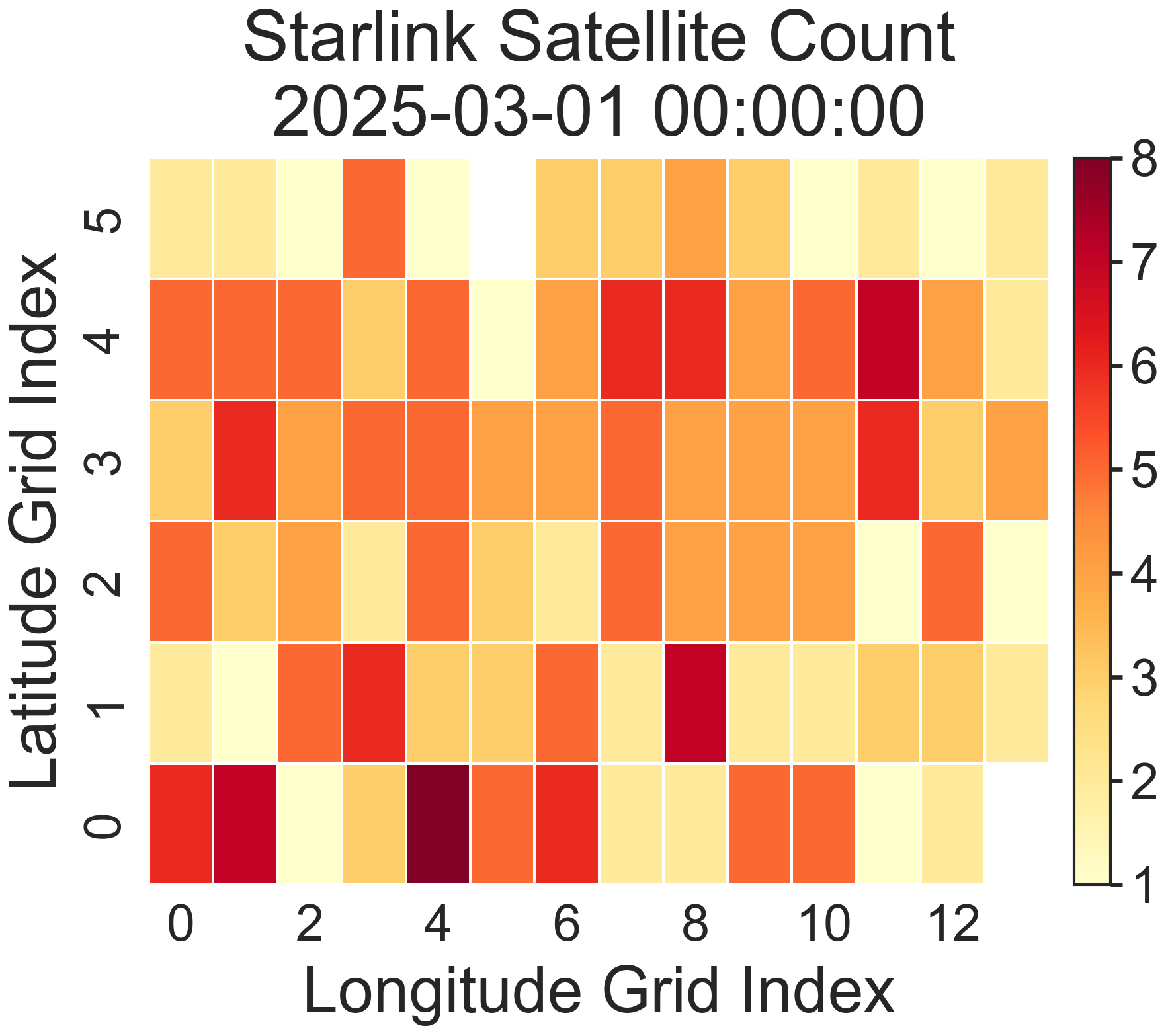}
  \end{subfigure}
  \hfill
  \begin{subfigure}[b]{0.32\linewidth}
    \centering
    \includegraphics[width=\linewidth]{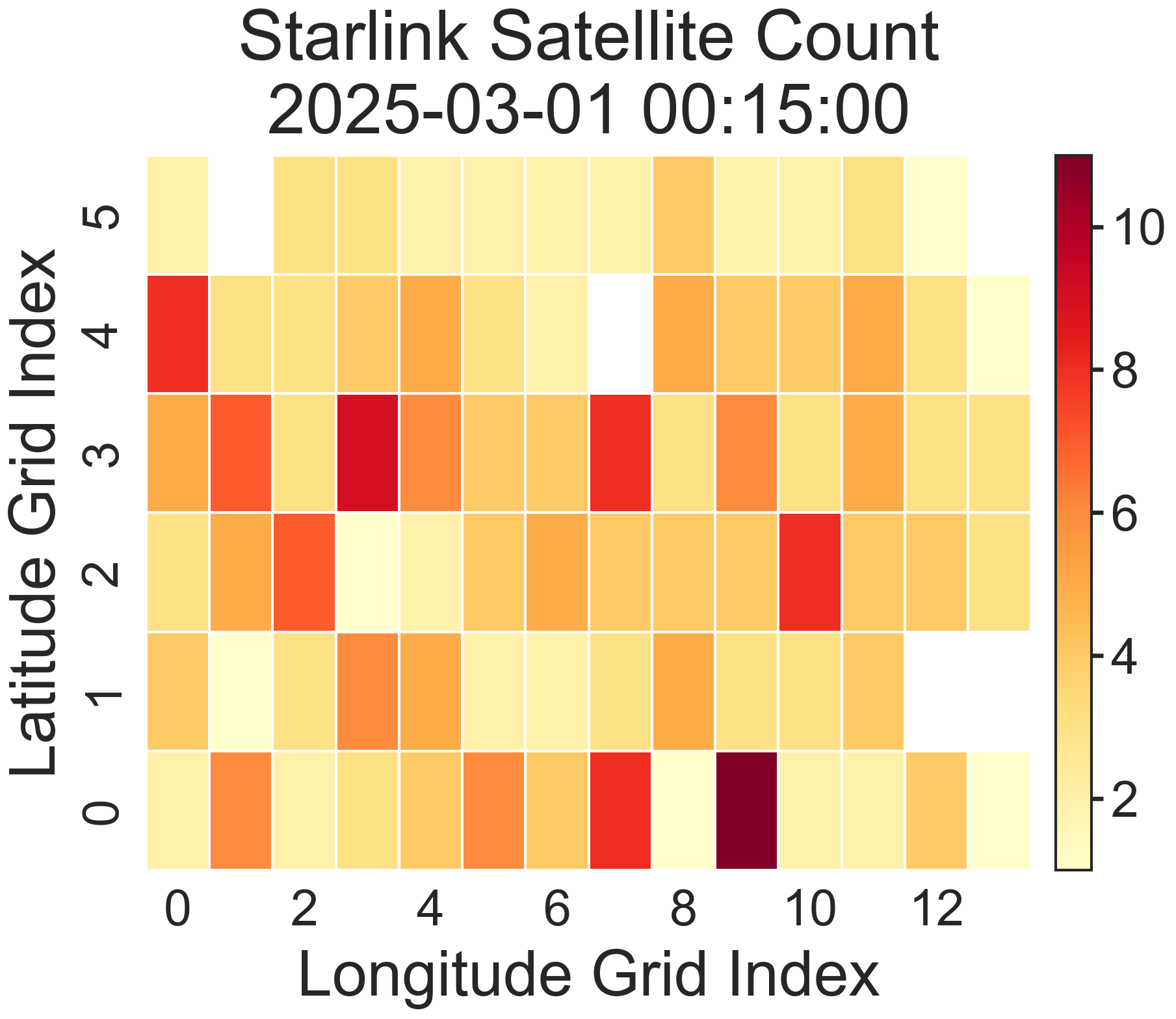}
  \end{subfigure}
  \hfill
  \begin{subfigure}[b]{0.32\linewidth}
    \centering
    \includegraphics[width=\linewidth]{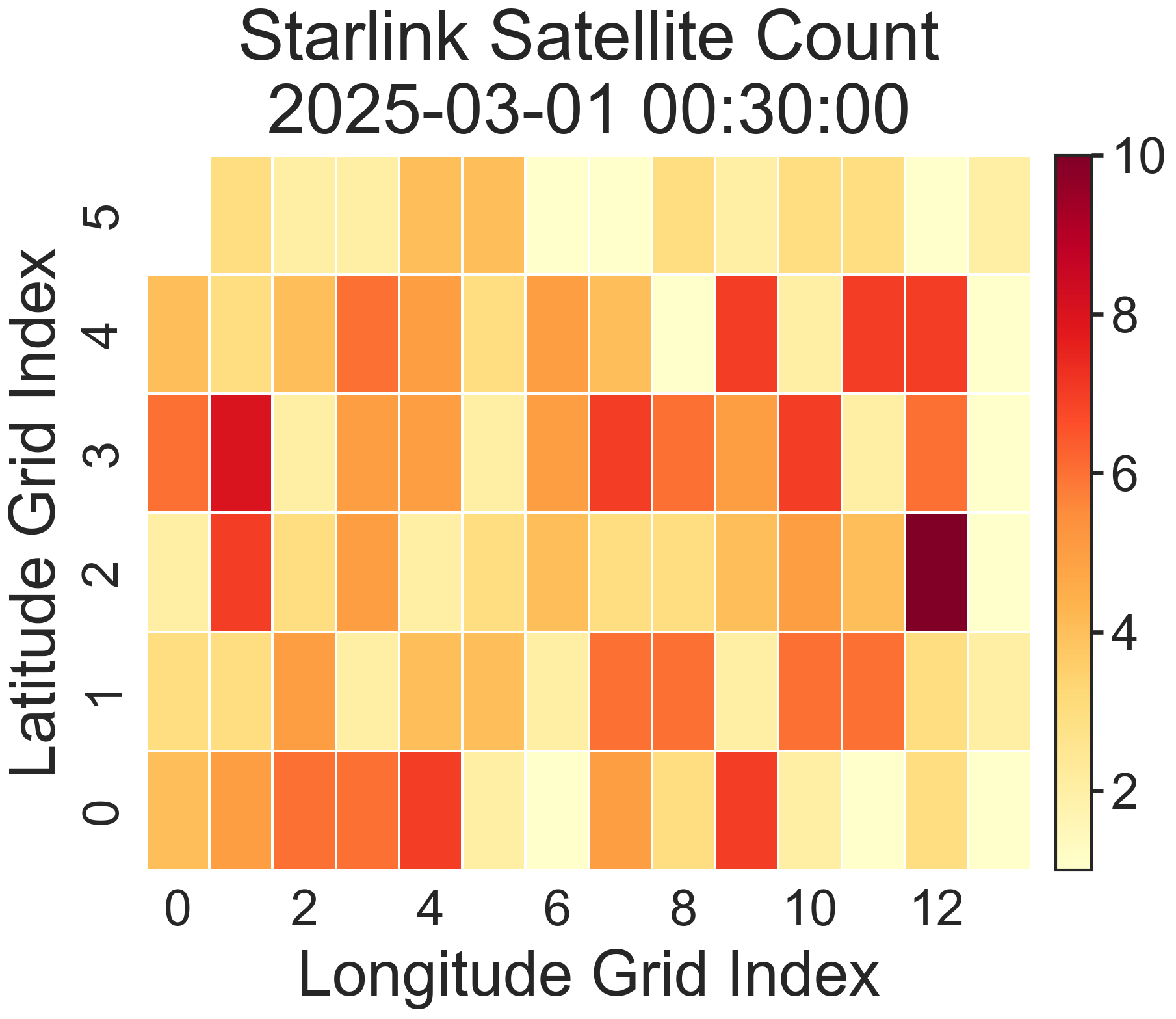}
  \end{subfigure}

  \caption{Temporal variation in linkable satellites.}
  \label{fig:Uneven}

\end{figure}

\begin{figure}[!tbp]
  \centering
  \includegraphics[trim=0bp 6.4bp 0bp 4.9bp,clip,width=0.9\linewidth]{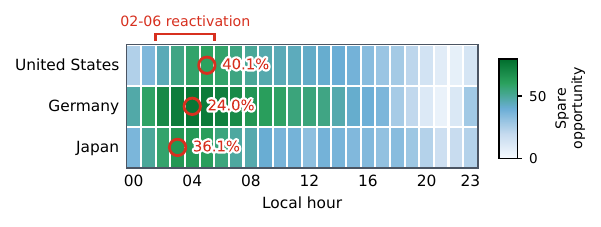}

  \caption{Diurnal spare-capacity rhythm in Starlink.}
  \label{fig:TeporalCountry}

\end{figure}

Modern LEO communication constellations use Walker-delta or related orbital patterns
to provide broad coverage~\cite{walker1984satellite_constellations}.  Even when
the constellation appears dense globally, the number of linkable satellites
above a given region varies with latitude, shell structure, and time.  Prior measurements~\cite{ssu_starlink_space_user} observe the same geographic
variation.  Figure~\ref{fig:Uneven} illustrates this effect by
counting Starlink satellites linkable from each 500~km~$\times$~500~km grid over
time.

Traffic demand is also strongly nonuniform.  Human population and broadband demand are
concentrated over land and vary by local time, while oceans cover most of the
Earth and carry little access traffic.  Cloudflare Radar measurements for
Starlink AS14593 show recurring nighttime troughs in multiple countries
(Figure~\ref{fig:TeporalCountry})~\cite{cloudflare_radar_as14593}.  These
troughs matter because a residual-service contract can be time-windowed: a
satellite that is too loaded during daytime may become safely admissible when
its footprint is in a late-night low-traffic region.

\begin{figure}[!tbp]
  \centering
  \includegraphics[trim=0bp 4.9bp 0bp 4.4bp,clip,width=0.9\linewidth]{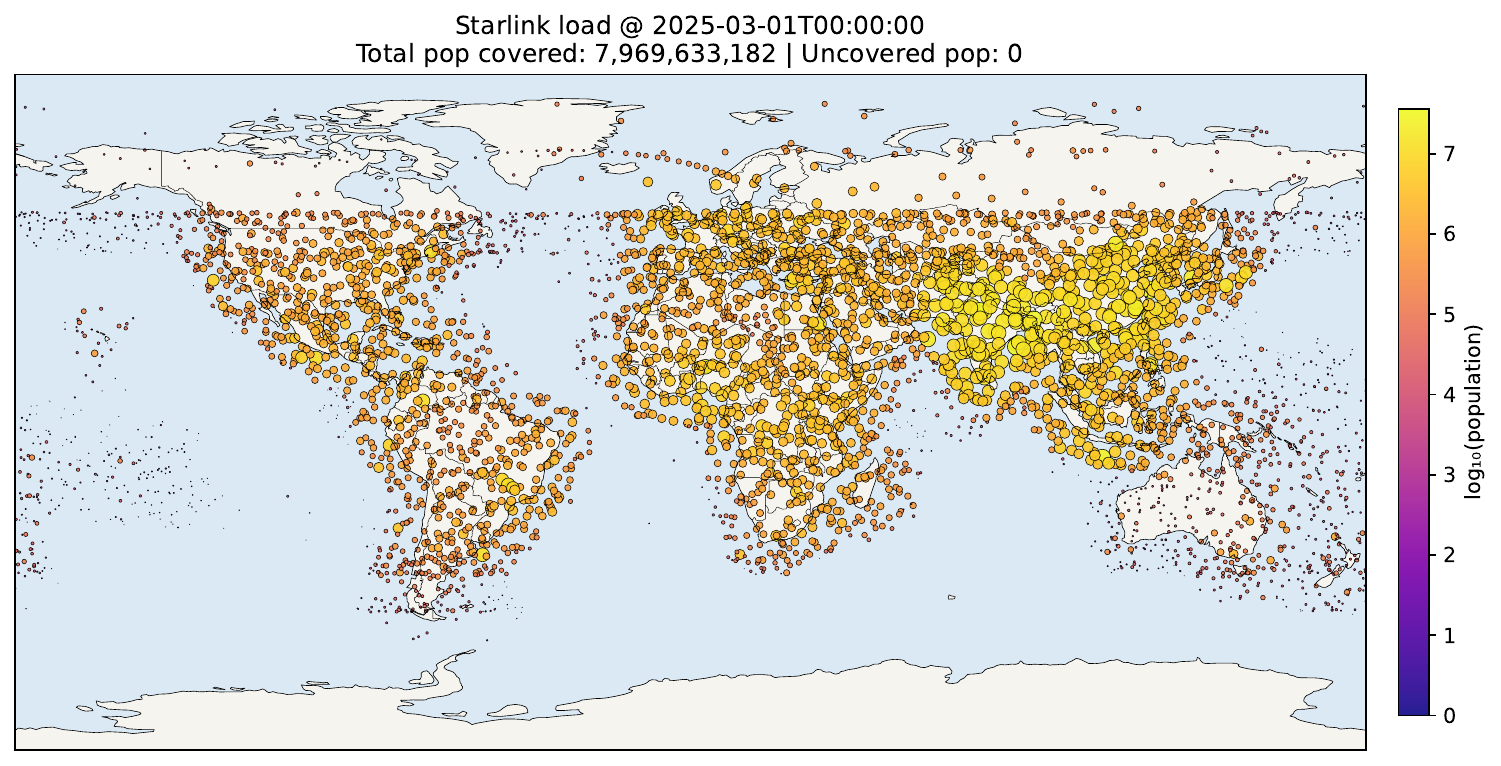}

  \caption{Population-derived load instance.}
  \label{fig:Starlink_Load_Heatmap}
\end{figure}

\begin{figure}[!tbp]
  \centering
  \includegraphics[width=\linewidth]{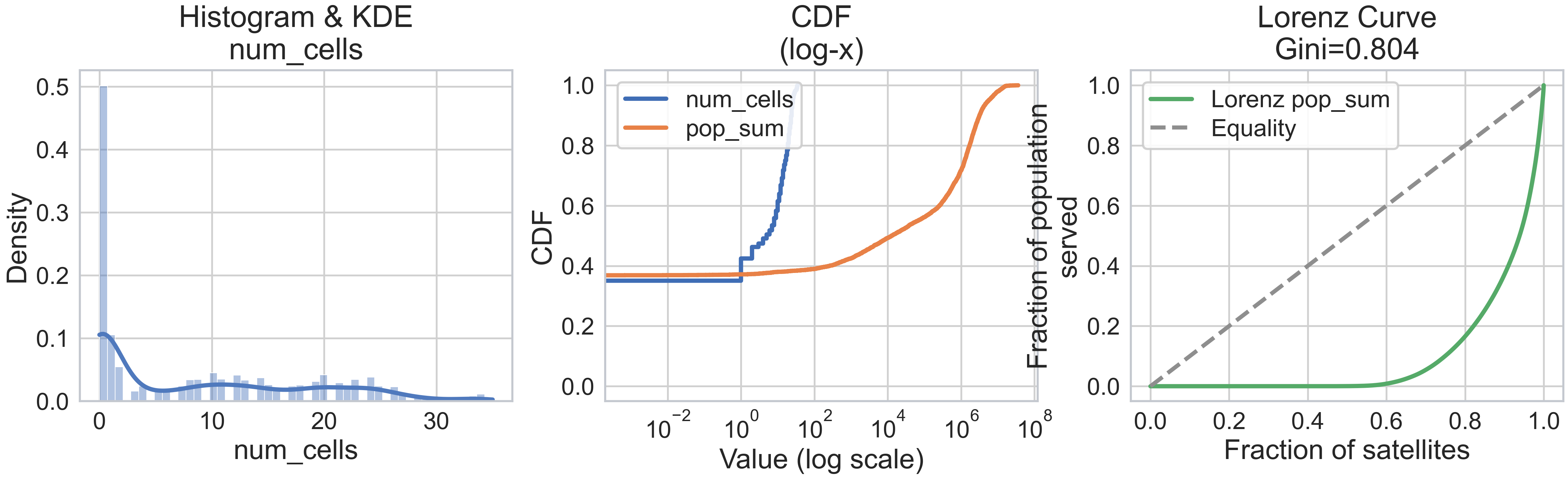}

  \caption{Load inequality including zero-load satellites.}

  \label{fig:Gini0.0}
\end{figure}

\begin{figure}[!tbp]
  \centering
  \includegraphics[width=\linewidth]{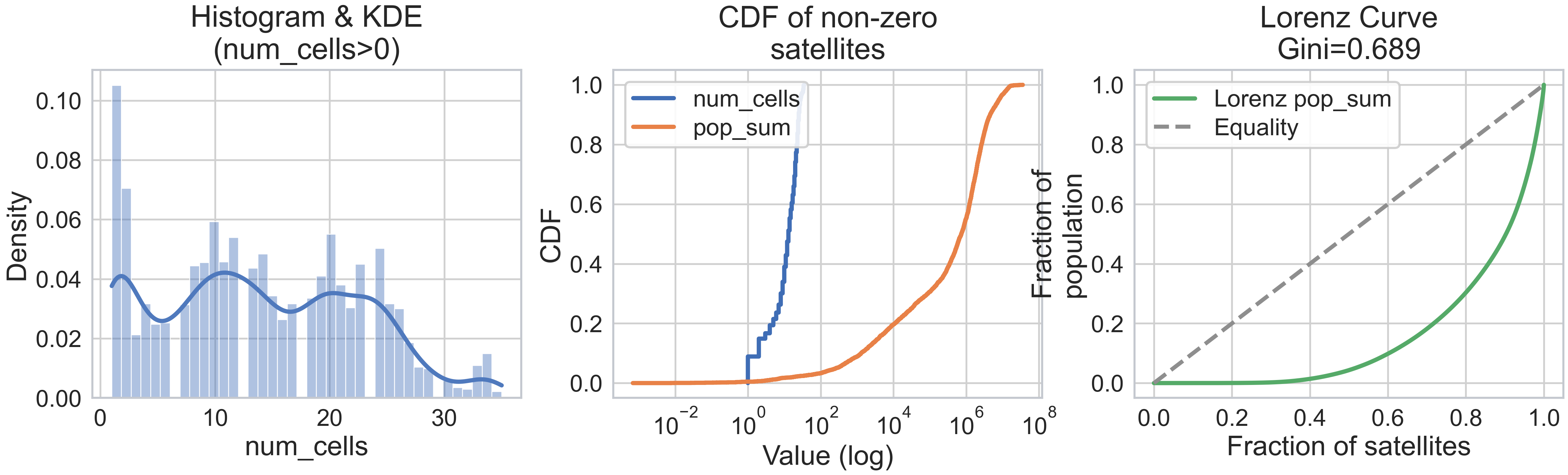}

  \caption{Load inequality excluding zero-load satellites.}
  \label{fig:GiniNo0}
\end{figure}

To quantify the structural mismatch, we assign WorldPop 1~km population grids
to linkable Starlink satellites and use the assigned population as a conservative
demand signal~\cite{worldpop_1km_2021_2022,worldpop_tatem2017}.  This is not a
claim that every person is a satellite user; it is a public, geographically
stable proxy for where primary demand is likely to constrain residual service, and adding aviation/maritime demand changes our load estimates by less than 1\%.
Figure~\ref{fig:Starlink_Load_Heatmap} shows one resulting load instance:
continental and coastal satellites carry orders-of-magnitude more assigned
population than satellites over oceans.
The inequality is large even before FreeRide makes any routing decision.  With
zero-load satellites excluded, the Gini coefficient reaches 0.689
(Figure~\ref{fig:GiniNo0}); including all satellites raises it to 0.804
(Figure~\ref{fig:Gini0.0}).  In time, individual satellites also exhibit very
different stability: the coefficient of variation (CV), the standard deviation
divided by the mean, distinguishes satellites that remain low-load for long periods
from satellites whose load changes rapidly.

\begin{figure}[!tbp]
  \centering
  \includegraphics[width=\linewidth]{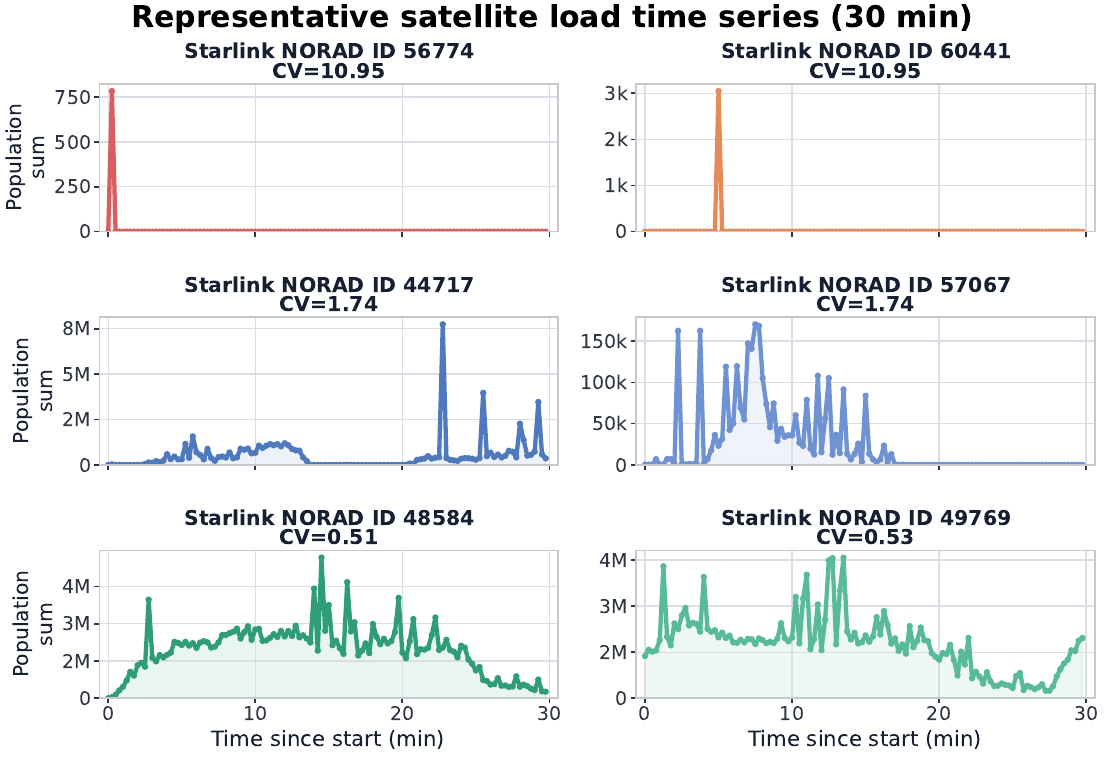}

  \caption{Representative satellite load time series.}

  \label{fig:sample_stars_timeseries}
\end{figure}

Figure~\ref{fig:sample_stars_timeseries} shows representative load traces.  Some
satellites remain nearly empty except for short spikes; some cross the admission
threshold frequently; others are stable but persistently high.  The important
point is that residual capacity is not a binary label.  A satellite that is
admissible at one instant may be a poor EO contact if it is likely to exceed the
operator's threshold during the next contact window.  FreeRide therefore treats
load stability as a link-quality signal.

\begin{figure}[!tbp]
  \centering

  \begin{subfigure}[t]{0.31\linewidth}
    \centering
    \includegraphics[width=\linewidth]{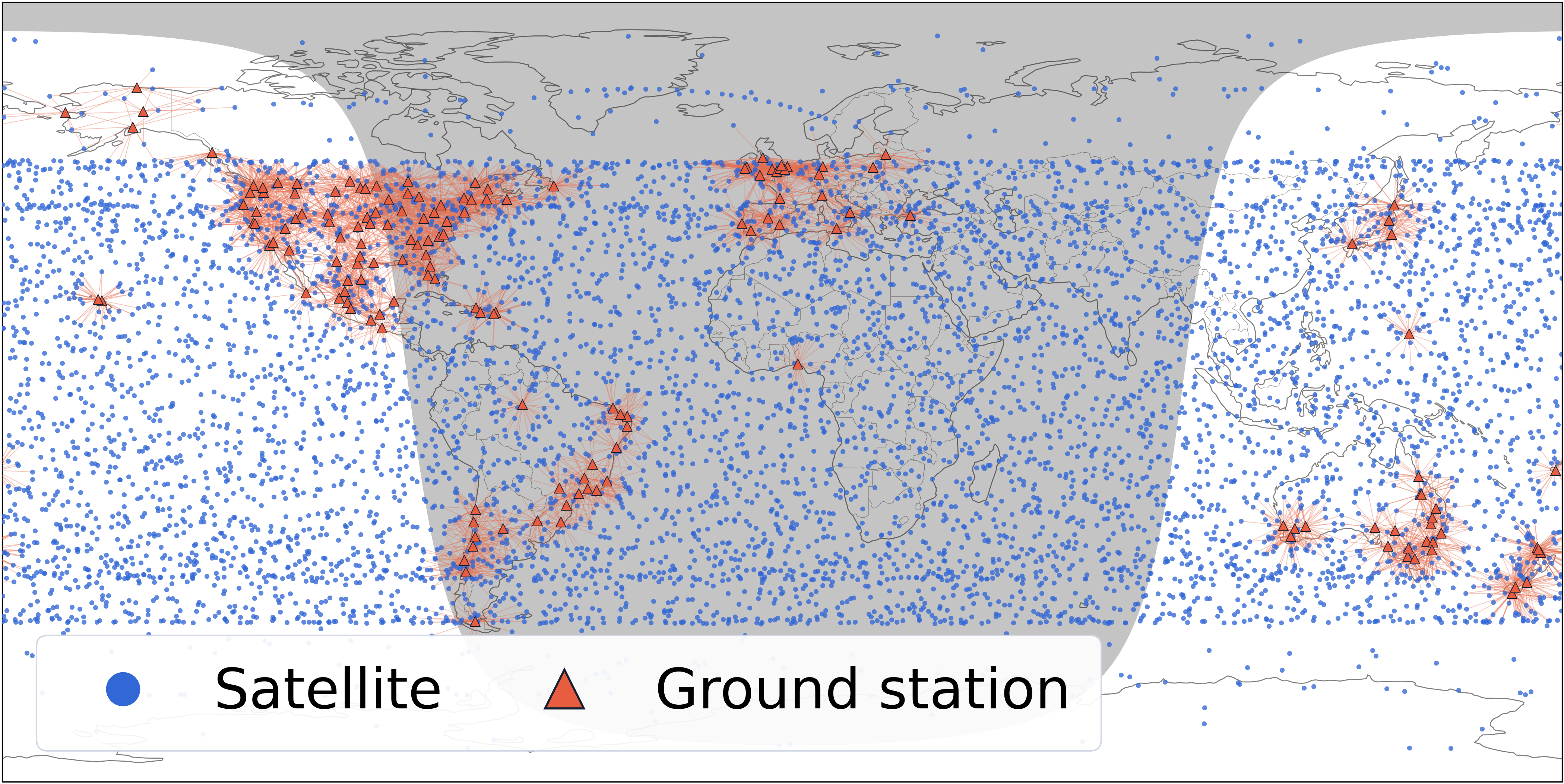}

    \caption{High}
    \label{fig:ThreePopulationThre:high}
  \end{subfigure}
  \hfill
  \begin{subfigure}[t]{0.31\linewidth}
    \centering
    \includegraphics[width=\linewidth]{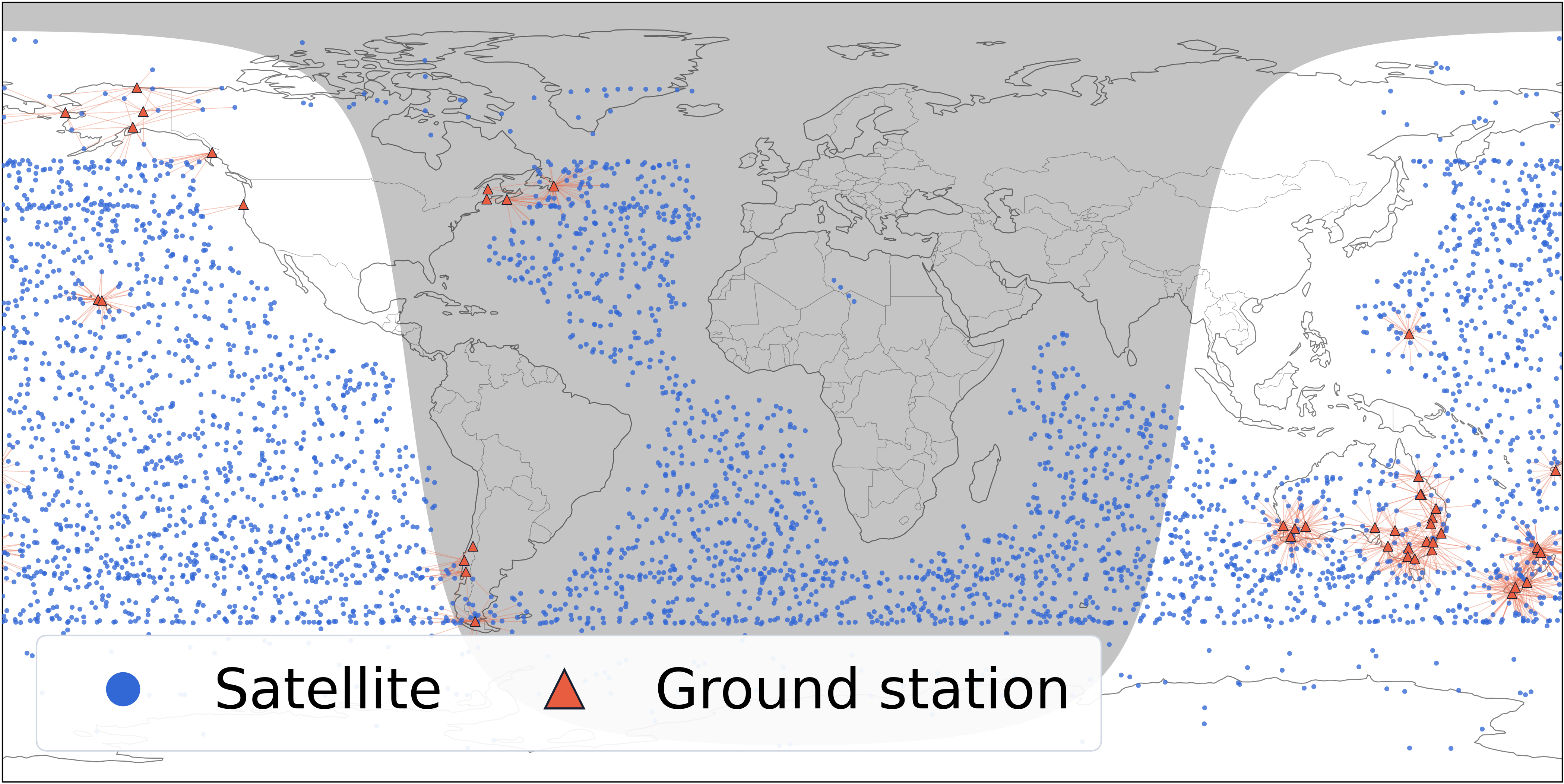}

    \caption{Middle}
    \label{fig:ThreePopulationThre:middle}
  \end{subfigure}
  \hfill
  \begin{subfigure}[t]{0.31\linewidth}
    \centering
    \includegraphics[width=\linewidth]{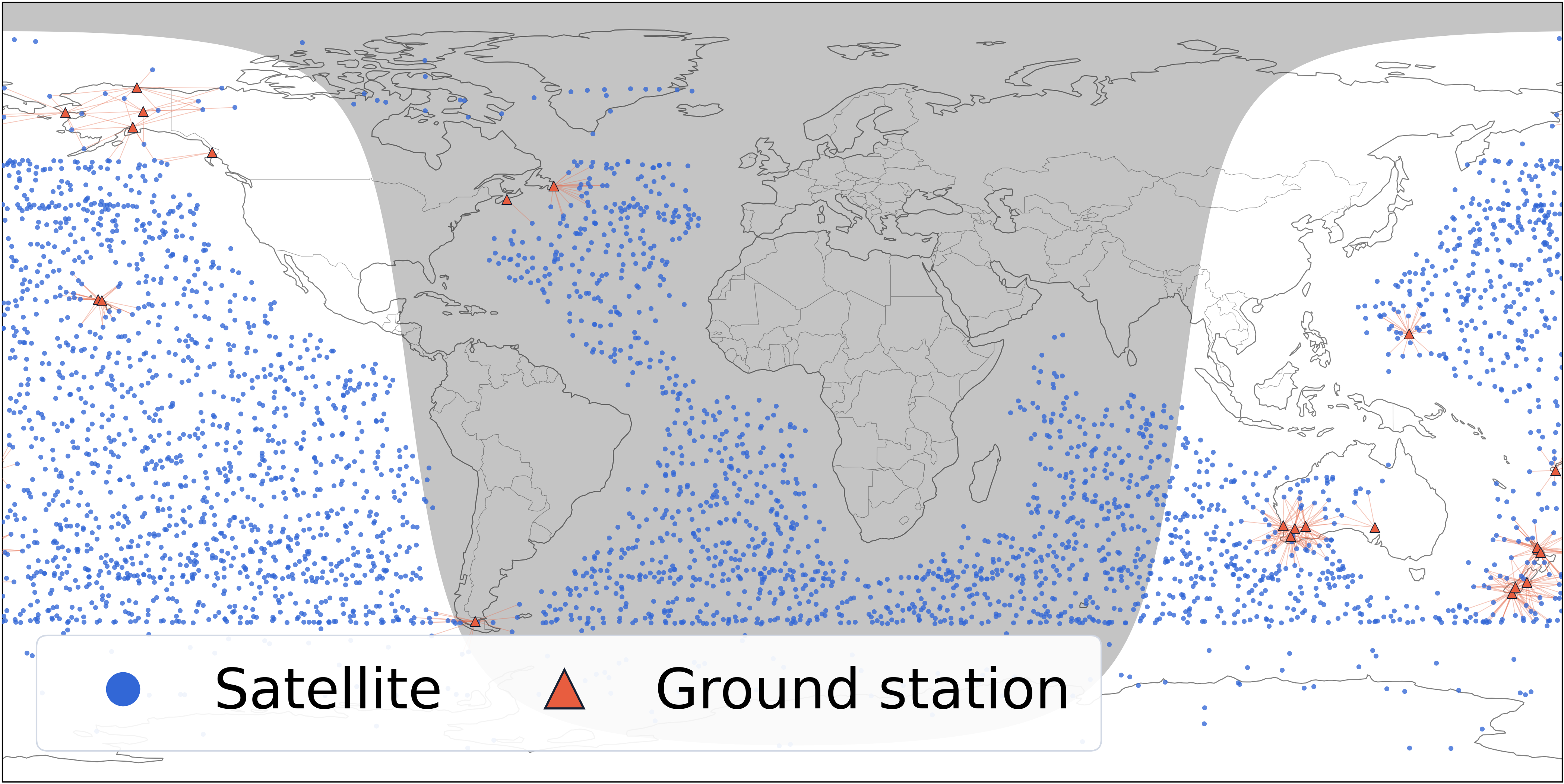}

    \caption{Low}
    \label{fig:ThreePopulationThre:low}
  \end{subfigure}

  \caption{Residual topology under 3 load thresholds.}

  \label{fig:ThreePopulationThre}
\end{figure}

Finally, residual admission changes topology, not just capacity.  Figure~\ref{fig:ThreePopulationThre} visualizes the remaining satellites and direct
ground-station links under increasingly strict load thresholds.  As the
threshold tightens, the residual network splits into geographically distinct
fragments, and many fragments lose immediate ground-station reachability.  This
is the key design pressure behind FreeRide: the residual service is attractive
because it exposes otherwise unused structure, but it cannot be used as a normal
end-to-end backbone.  The rest of the paper therefore treats residual admission,
geographic intent, and cell custody as one coupled problem.

\section{Design of FreeRide}
FreeRide is built on the residual-service contract: primary users are
served first, and EO traffic only uses relay, storage, and egress
opportunities that remain admissible after that decision.  This section turns
that contract into three mechanisms.  First, residual admission decides which
EO--communication contacts are stable and useful (\S\ref{sec:link}).  Second, a
load-aware route-intent selector chooses paths over the fragmented residual
topology according to future load, persistence, and egress quality
(\S\ref{sec:usage}).
Third, cell-centric custody preserves bulk EO data until the residual network
can drain it (\S\ref{sec:cell-custody}).

\noindent\textbf{Residual Service Contract.}
FreeRide uses an operator-controlled contract rather than direct access to
private traffic-engineering state.  At each admission epoch, the operator
issues bounded residual descriptors for admitted satellites/cells, residual
relay capacity, storage budget, GSL egress budget, reactivation windows,
expiry time, stale time, uncertainty or confidence interval, and a preemption
token.  The EO
tenant may reserve, transmit, and store data only within the advertised relay,
storage, and egress budgets, which are accounted separately.  Primary traffic
always has priority: if a descriptor expires or is preempted, FreeRide must
stop using the corresponding link, storage slot, or egress budget and repair
only its EO routing/custody state.  Therefore, assuming correct budget
enforcement by the operator, FreeRide cannot exceed the exposed residual relay,
storage, or egress budget; descriptor error or preemption can increase EO
backlog, but it does not violate primary-service isolation.

\subsection{Spatiotemporal Pattern-Aware Link Selection}
\label{sec:link}

\begin{figure}[!tbp]
    \centering
    \includegraphics[trim=0bp 13.9bp 0bp 3.9bp,clip,width=0.98\linewidth]{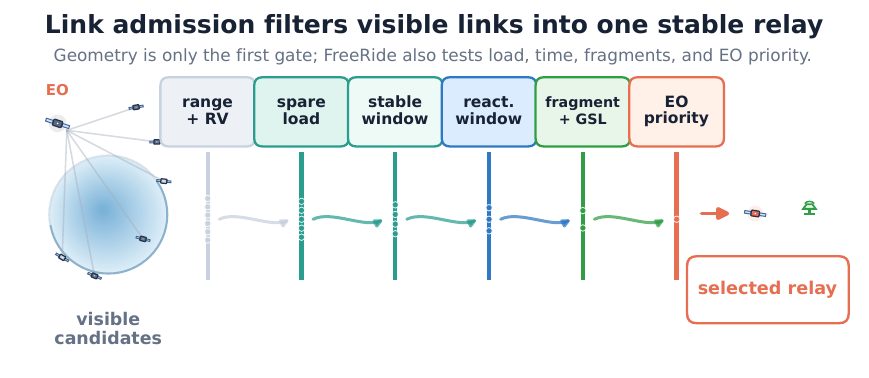}

    \caption{FreeRide's link-admission pipeline.}

    \label{fig:link-admission-mechanism}
\end{figure}

Residual admission is the first line of defense for the primary-first contract.
A visible EO--communication contact is not automatically usable: the serving
satellite may soon exceed the residual threshold, may sit in a fragment with no
egress, or may offer too little contact time for the EO backlog.  Figure~\ref{fig:link-admission-mechanism} summarizes FreeRide's admission pipeline.  A
candidate contact passes through geometry, load admissibility, temporal
stability, time-window reactivation, and fragment/ground-station reachability before it can carry EO data.

\noindent\textbf{Why snapshot idleness is insufficient.}
A snapshot-only selector would admit a satellite whenever it is currently below
the operator's residual threshold.  This is too weak for EO transport.  It
ignores whether the satellite will remain admissible during the contact, whether
the surrounding fragment can reach a ground egress, and whether the contact
matches the EO satellite's urgent/bulk backlog.  FreeRide therefore treats
admission as a short-horizon service decision, not as a per-node label.

\noindent\textbf{Temporal quality of residual resources.}
FreeRide distinguishes residual opportunities by their expected duration,
variability, and survival over a contact-relevant horizon.
Stable residual nodes are preferred because they sustain transfer without
repeated reconfiguration.  Volatile nodes are deprioritized even when currently
admissible because they are more likely to be reclaimed by primary traffic
before an EO transfer completes.

\begin{figure}[!tbp]
    \centering
    \includegraphics[width=0.8\linewidth]{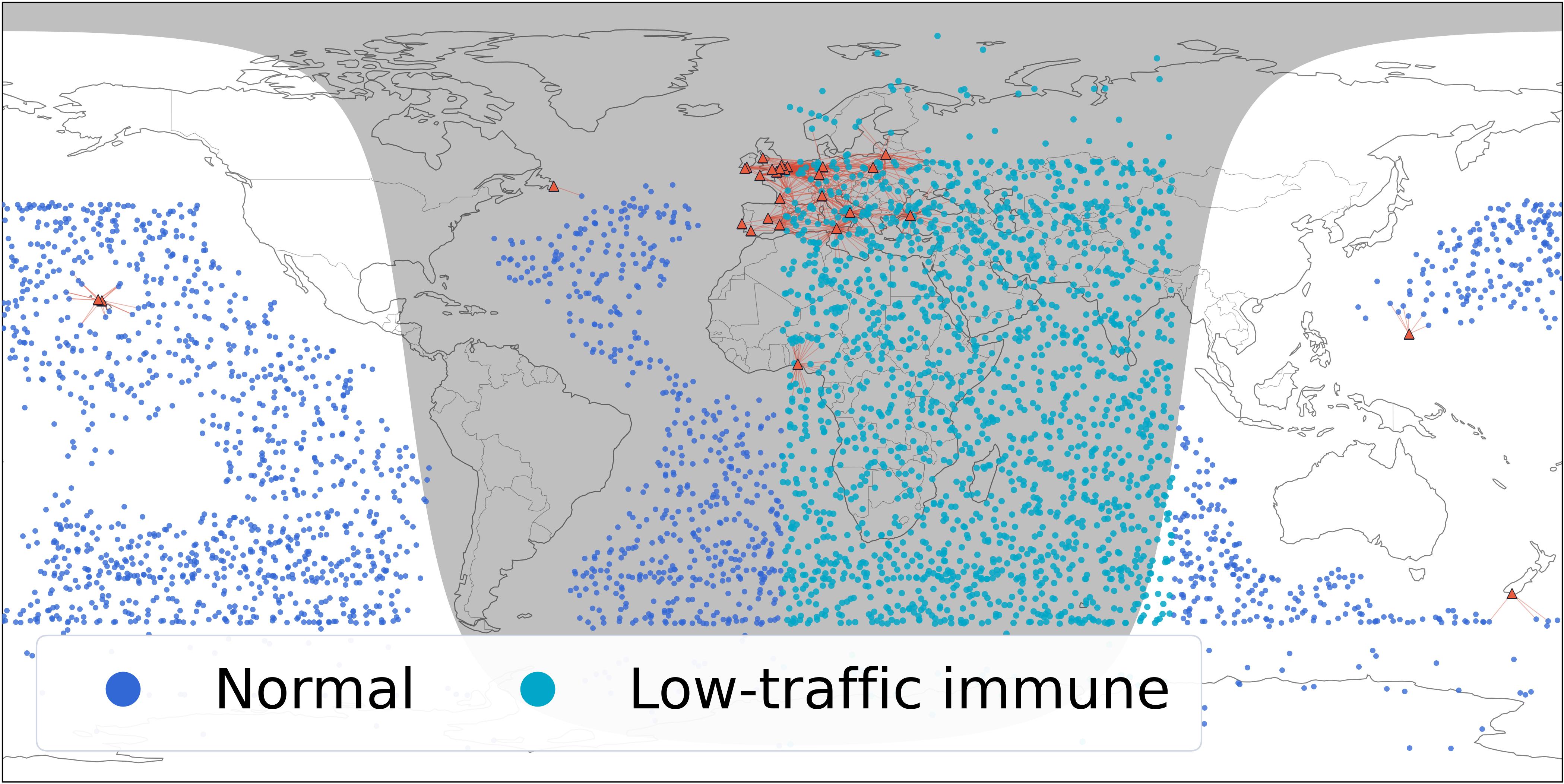}

    \caption{Example of time-window reactivation.}

    \label{fig:lowtraffic}
\end{figure}

\noindent\textbf{Time-window reactivation.}
Residual service need not use a static load label.  Because access traffic has
recurring local-time troughs, an operator can temporarily expose additional
capacity in regions whose predicted primary demand remains below a safety
threshold.  FreeRide models this as \emph{reactivation}: satellites in a
late-night low-traffic window become admissible only for the duration when
the threshold is expected to hold.  Figure~\ref{fig:lowtraffic} shows one
snapshot.  Reactivation is valuable because it increases both attachment
opportunities and ground-egress opportunities, but it remains conservative
because it is still filtered by future load stability.

\noindent\textbf{Fragment-aware valuation.}
An admissible satellite in a dead-end fragment may be harmless to primary users
but useless for EO delivery.  FreeRide therefore values a contact by its
fragment context: whether the fragment is growing or shrinking, whether it has
ground-station reachability, and whether it can bridge toward a future drain
opportunity.  This makes residual admission an end-to-end usefulness decision.

In summary, residual admission converts load variation and fragmentation from
hidden failure modes into explicit link-quality signals.  Only contacts that
are safe for the primary service and useful for EO delivery enter the forwarding
and custody substrate.

\subsection{Load-Aware Residual Intent Selection}
\label{sec:usage}

Residual admission figures out usable links; it does not decide how EO
traffic should move through the residual network.  Once load is considered, shortest-path routing on the full
constellation is no longer meaningful: an apparently short path may cross
satellites that should be reserved for primary users, enter a fragment that
will soon lose connectivity, or consume the few GSL opportunities available to
urgent traffic.  FreeRide therefore performs \emph{load-aware residual routing}:
it selects route intents on the admitted topology using both network geometry
and future residual-service quality.

FreeRide uses geographic multipath anycast as the route representation because
it separates a stable routing decision from fast satellite motion.  The control
plane expresses where data should move in terms of geographic cells; the data
plane realizes each cell-to-cell step using whichever admitted satellites and
ISLs currently make that step feasible.  This builds on the insight behind
geographic/hierarchical LEO routing~\cite{short_mobicom24,tinyleo}, but the
optimization target is different: FreeRide is not routing on a planned full
constellation, but on a residual, load-constrained, and
egress-scarce graph.

\begin{figure}[!tbp]
    \centering
    \includegraphics[trim=0bp 25.4bp 0bp 5.4bp,clip,width=0.98\linewidth]{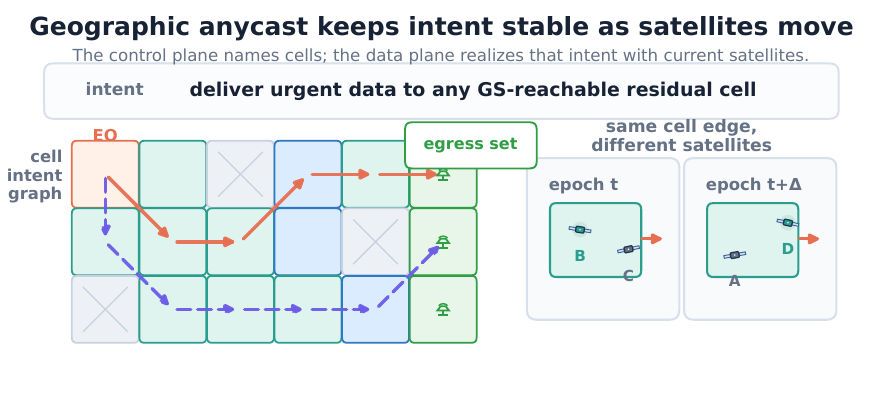}

    \caption{Geographic multipath anycast in FreeRide.}

    \label{fig:geographic-anycast-mechanism}
\end{figure}

\noindent\textbf{Cell-level route intents.}
FreeRide partitions the Earth into cells and treats each cell as a stable
routing object.  A route intent is a sequence of cells from an EO ingress cell
toward one or more egress cells.  An inter-cell step is admissible only if it
can be realized by satellites that pass the residual-admission (\S\ref{sec:link}).  Within a cell, packets are anycast to any admitted satellite currently covering it; across cells, the controller keeps multiple
candidate next cells so that the data plane can continue when one realization
disappears.  The FreeRide contribution is the load-aware anycast intent
selection: deciding which residual intents should carry EO traffic under
primary-load, persistence, fragment, and egress constraints.

\noindent\textbf{Intent compilation.}
FreeRide compiles route intents on a time-indexed geographic graph.  Let
$\mathcal{C}$ denote the set of cells.  At epoch $t$, a directed edge
$(c_i,c_j)\in\mathcal{E}(t)$ means that at least one admitted satellite/ISL
realization can forward data from cell $c_i$ to cell $c_j$.  Let
$c_{\mathrm{src}}(t)$ be the EO ingress cell and $\mathcal{G}(t)$ be the set of
admissible egress cells with ground-station reachability.  FreeRide selects a
cell sequence
$\pi(t)=\langle c_0,c_1,\ldots,c_K\rangle$, where
$c_0=c_{\mathrm{src}}(t)$ and $c_K\in\mathcal{G}(t)$, by solving:
\begin{equation}
\label{eq:intent-opt}
\min_{\pi(t)} \ \sum_{k=0}^{K-1} \Phi(c_k,c_{k+1},t)
\quad
\text{s.t.} \quad
(c_k,c_{k+1})\in\mathcal{E}_{\mathrm{adm}}(t),\ \forall k .
\end{equation}
Here $\mathcal{E}_{\mathrm{adm}}(t)$ contains only edges whose satellite
realizations satisfy the residual-service contract.  For any candidate
satellite $s$ used to realize an edge, FreeRide requires:
\begin{equation}
\label{eq:admit}
\max_{\tau\in[t,\,t+\Delta]}\hat{L}_s(\tau) \le \theta ,
\end{equation}
where $\hat{L}_s(\tau)$ is the predicted primary-load signal, $\theta$ is the
operator's residual-admission threshold, and $\Delta$ is the robustness horizon.
Thus, load-aware routing is enforced in the feasible set itself, not added as a
post-hoc preference after ordinary routing.

\noindent\textbf{Four residual intent costs.}
FreeRide instantiates $\Phi(\cdot)$ according to the service intent.

\noindent\textbf{(1) Minimum-latency anycast.}
For urgent data, FreeRide prefers intents with low propagation and waiting cost:
\begin{equation}
\label{eq:phi-lat}
\Phi_{\mathrm{lat}}(c_i,c_j,t)=\hat{d}(c_i,c_j,t),
\end{equation}
where $\hat{d}$ includes geometric propagation and expected waiting due to
intermittent residual feasibility.

\noindent\textbf{(2) High-persistence anycast.}
For data that must remain serviceable over multiple future intervals, FreeRide
penalizes edges whose realizations are likely to disappear:
\begin{equation}
\label{eq:phi-pers}
\Phi_{\mathrm{pers}}(c_i,c_j,t)
=-\log \hat{p}_{\mathrm{surv}}(c_i,c_j,t),
\end{equation}
where $\hat{p}_{\mathrm{surv}}$ is the edge's physical and residual-admission probability over the next-hop horizon. Its negative-log form makes path reliability additive.

\noindent\textbf{(3) Residual-exposure-aware anycast.}
Even if an edge is currently admissible, it may run close to regions where
primary load is rising.  FreeRide therefore prefers edges with a larger residual
safety margin:
\begin{equation}
\label{eq:phi-exp}
\Phi_{\mathrm{exp}}(c_i,c_j,t)
=\hat{d}(c_i,c_j,t)+\alpha\cdot\hat{e}(c_i,c_j,t),
\end{equation}
where $\hat{e}$ estimates the load exposure of the edge and its nearby
satellites over the future horizon.  Higher exposure increases the cost because
such paths are more likely to be preempted by primary demand.

\noindent\textbf{(4) Fragment-bridging anycast.}
For fragmented residual topologies, an intent should move data toward regions
with better egress, not merely toward nearby cells.  FreeRide captures this by:
\begin{equation}
\label{eq:phi-frag}
\Phi_{\mathrm{frag}}(c_i,c_j,t)
=\hat{d}(c_i,c_j,t)-\beta\cdot\hat{g}(c_j,t),
\end{equation}
where $\hat{g}(c_j,t)$ estimates the fragment gain of entering cell $c_j$,
including GS reachability, component size, and expected improvement in future
drain opportunity.
FreeRide can combine these intents through a weighted objective:
\begin{equation}
\label{eq:phi-mix}
\Phi =
w_1\Phi_{\mathrm{lat}}+
w_2\Phi_{\mathrm{pers}}+
w_3\Phi_{\mathrm{exp}}+
w_4\Phi_{\mathrm{frag}} .
\end{equation}
Urgent data emphasizes $\Phi_{\mathrm{lat}}$ and $\Phi_{\mathrm{frag}}$; bulk
custody emphasizes persistence, low exposure, and future drain opportunity.
At each control epoch, FreeRide refreshes admissible realizations and evaluates
their expected service over the remaining delivery horizon. It retains the
current realization while it remains admissible and best ranked, and otherwise
selects an admissible replacement when one is available, without extending the
delivery deadline.

\noindent\textbf{Interface to custody.}
The routing output is not merely a next hop. It also identifies optimal, fragile, and long-term residual-admitted drain regions for the custody layer. Consequently, FreeRide reuses the same cell abstraction in
\S\ref{sec:cell-custody}: load-aware residual routing moves urgent data now and
guides where bulk data should be stored for later drain.

\subsection{Cell-Centric Data Custody and Priority Drain}
\label{sec:cell-custody}

Sections~\ref{sec:link} and~\ref{sec:usage} answer two
questions: which residual contacts are admissible, and which load-aware route
intents should carry EO traffic through the residual graph.  We now use them to
solve the harder EO problem: preserving a large raw data stream when end-to-end
residual paths are intermittent.  EO data is not homogeneous.  Acquisition
metadata already records time, location, mission target, tags, and deadlines;
sun-synchronous orbits also make future local-time passes predictable.
FreeRide uses this observation to avoid communication-side semantic analysis: the EO operator marks a small urgent portion and a larger bulk portion at acquisition time.
The custody layer makes four decisions: \emph{classify} EO data into urgent and
bulk streams, \emph{place} bulk data into a reachable residual custody cell,
\emph{maintain} shards as satellites enter and leave the cell, and
\emph{drain} the stored data when reactivation or GSL capacity becomes
favorable.

This leads to a pure data-flow design.  Urgent data is forwarded immediately
through the best residual or reactivated route selected by
\S\ref{sec:usage}.  Bulk data is not greedily pushed through a fragmented
network.  Instead, the EO satellite hands it to a selected custody cell that is
favorable for storage and later egress: the cell should contain satellites
admitted by the residual policy, have enough storage-bearing custodians, and be
reachable from the EO pass without materially increasing urgent backlog.  Once
admitted, bulk data is kept alive by a local custody loop among communication
satellites currently serving that selected cell.  When time-window reactivation
or GSL availability exposes new egress opportunities, FreeRide drains the
accumulated bulk data.  Since many EO satellites are sun-synchronous, their
local-time passes are predictable; FreeRide can preferentially offload and
drain more data when an EO pass intersects a residual custody cell that is close
to a reactivation-available time zone.  In contrast to node-centric
store-carry-forward schemes in delay-tolerant networking (DTN)~\cite{
bpv7_rfc9171,bp_rfc5050}, FreeRide uses \emph{cell-centric custody}: the cell is
the stable owner of the data, while individual satellites are only transient
custodians.

\begin{figure}[!tbp]
    \centering
    \includegraphics[trim=0bp 16.9bp 0bp 6.4bp,clip,width=0.98\linewidth]{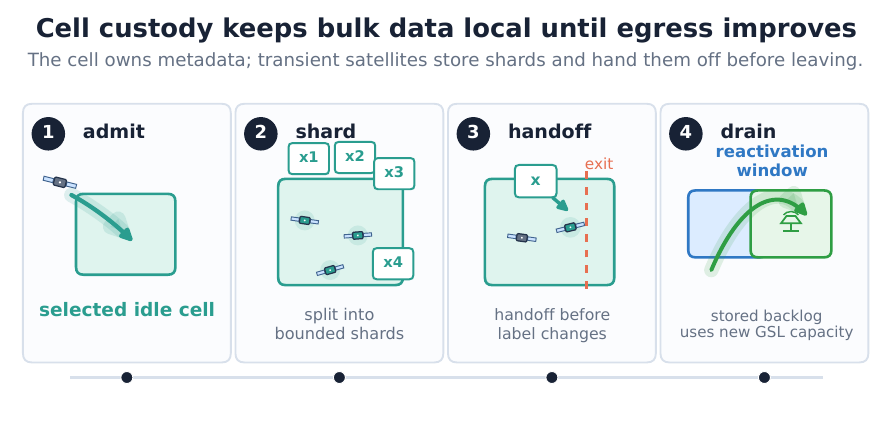}

    \caption{Cell-custody lifecycle.}

    \label{fig:cell-custody-lifecycle}
\end{figure}

Figure~\ref{fig:cell-custody-lifecycle} shows the resulting lifecycle.  Bulk
data is admitted into a selected residual custody cell, split into bounded
shards, kept alive through local handoff before custodians leave the cell, and
drained when reactivation or ground-station capacity becomes favorable.

\subsubsection{Metadata-driven data classes.}
Let the EO data sample be
$ o = \langle t_o, \ell_o, D_o, \rho_o, \Delta_o \rangle ,$
where $t_o$ is the acquisition time, $\ell_o$ is the geographic target, $D_o$ is
the generated data volume, $\rho_o$ is the urgent-data ratio, and $\Delta_o$ is
the deadline for the urgent part.  The acquisition location defines the data's
semantics, but it does not define where the data must be stored.  Let $a_o = \mathsf{cell}(\ell_o)$
be the acquisition cell.  FreeRide splits the data into $ D_o^{u} = \rho_o D_o, D_o^{b} = (1-\rho_o)D_o ,$
where $D_o^{u}$ enters the urgent transfer queue and $D_o^{b}$ enters the
bulk custody queue.

\noindent\textbf{Constrained custody-cell selection.}
FreeRide does not choose an arbitrary cell for bulk custody.  The candidate
cells are induced by the same EO--communication attachment constraints used in
Section~\ref{sec:link}.  For an EO satellite $e$ at epoch $t$, let$
    \mathcal{A}_e(t)=
    \{s : d_{e,s}(t)\le d_{\max},
          v^{\mathrm{rel}}_{e,s}(t)\le v_{\max},
          s\in\mathcal{A}_{\mathrm{link}}(t),
          T^{\mathrm{stable}}_{e,s}(t)\ge T_{\min}\} $
be the set of communication satellites that are geometrically reachable,
relative-velocity compatible, admitted by the residual-admission rule, and
stable long enough to receive data.  A cell can be selected for custody only if
at least one satellite in $\mathcal{A}_e(\tau)$ belongs to that cell for some
$\tau$ in the planning horizon $[t_o,t_o+\Gamma_o]$.  This ensures that the
first step of custody is a stable data input into an actually reachable
residual cell, rather than a logical placement decision detached from the
physical link.

Among these feasible cells, FreeRide uses an ordered policy rather than an
unconstrained weighted score.  It first keeps only cells that can accept a
minimum amount of bulk data without violating the urgent-data deadline or the EO
satellite's backlog budget.  It then prefers cells whose communication
satellites are all admitted by the conservative residual policy; if no such
cell is reachable, it chooses among high-admissible-density cells.  Next, it prefers cells that are currently in, or
will soon enter, a reactivation-available local-time window and that have higher
post reactivation egress capacity to ground stations.  Remaining ties are broken
by the additional waiting/backlog cost imposed on the EO satellite.  Thus,
FreeRide's custody-cell choice is a continuation of the link-selection decision:
Section~\ref{sec:link} guarantees stable input, while Section~\ref{sec:cell-custody}
chooses where that input is most likely to survive and drain. It does not require the communication constellation to run inference or content analysis, but only needs the acquisition plan and a policy table mapping locations and times to urgency classes.

\subsubsection{Cells as custody regions.}
The same cells used by
Section~\ref{sec:usage} for forwarding intents are reused as custody
regions.  A satellite $s$ at time $t$ advertises a cell label
$\mathsf{cell}(s,t)$.  As long as $s$ remains inside cell $c$, it can serve as a
local custodian for data assigned to custody cell $c$.  Let
$  K_c(t) =    \{s : \mathsf{cell}(s,t)=c \wedge s \in \mathcal{A}_{\mathrm{link}}(t)\} $
be the admissible custodian set of cell $c$ at time $t$, where
$\mathcal{A}_{\mathrm{link}}(t)$ is the set of communication satellites admitted
by the link-selection rule in Section~\ref{sec:link}.

\subsubsection{Sharded custody inside a cell.}
A bulk object is divided into
small shards:
   $ D_o^{b} = \sum_{i=1}^{m_o} x_i.$
Each shard $x_i$ is assigned to one or more custodians in $K_{h_o}(t_h)$, where
$t_h$ is the time at which the EO satellite successfully hands bulk data to the
selected custody cell.  The default policy is to spread shards across many
communication satellites in the same cell, subject to per-satellite storage
limits.
For reliability, FreeRide can store $r$ replicas per shard or use an erasure
coding policy in which any $k$ out of $n$ fragments reconstruct the object.  The
replication factor is a policy knob.  Higher replication improves survival under
short custodian residence times and residual-link failures, but consumes more
storage and local transfer bandwidth.

\subsubsection{Custody transfer before cell exit.}
The critical requirement is that a satellite holding a shard must complete custody transfer before its cell label
changes.
Let $t_{\mathrm{exit}}(s,c,t)$ be the predicted time at which satellite $s$
leaves cell $c$, given its position at time $t$.  A satellite $s$ currently
holding shard $x$ in cell $c$ selects a successor
$ s' \in K_c(t) $
that is expected to remain in the cell after $s$ leaves.  A natural policy is
\[
    s' =
    \arg\max_{v \in K_c(t) \setminus \{s\}}
    t_{\mathrm{exit}}(v,c,t),
\]
with ties broken by local link quality and residual storage.

The transfer is feasible if
\begin{equation}
    \label{eq:custody-transfer}
    \frac{|x|}{B_{s,s'}(t)} + \delta_{\mathrm{ctrl}}
    \le
    \min \{ t_{\mathrm{exit}}(s,c,t), t_{\mathrm{exit}}(s',c,t) \} - t .
\end{equation}
where $B_{s,s'}(t)$ is the available local transfer rate and
$\delta_{\mathrm{ctrl}}$ is the control overhead for announcing, accepting, and
committing the custody transfer.  If Eq.~\eqref{eq:custody-transfer} holds, the
successor accepts the shard and the old custodian releases its responsibility.
If it does not hold, the shard is recovered from another replica, repaired from
erasure-coded fragments, or counted as a custody miss.  The satellite
is never delayed from leaving the cell; only the logical custody of the shard is
affected.

\begin{figure}[!tbp]
    \centering
    \includegraphics[trim=0bp 11.4bp 0bp 5.9bp,clip,width=0.98\linewidth]{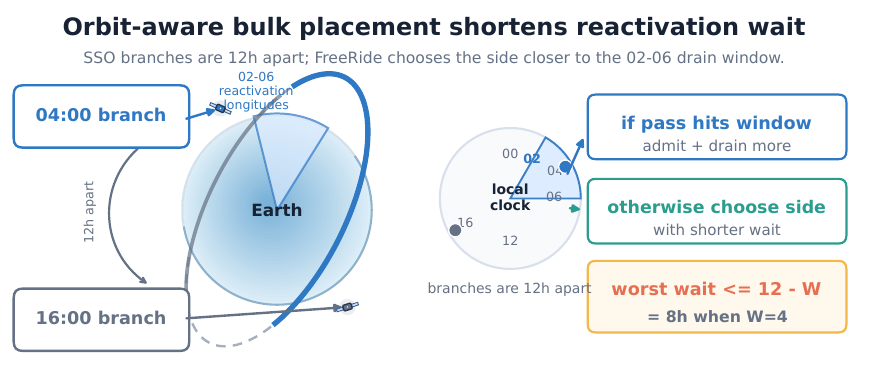}

    \caption{Orbit-aware custody placement around reactivation windows.}

    \label{fig:reactivation-placement-clock}
\end{figure}

\subsubsection{Reactivation-aware draining.}
FreeRide couples custody with the time-window reactivation mechanism introduced in
Section~\ref{sec:link}.  Let $G_0(t)$ be the strict residual topology
and $G_R(t,w)$ be the topology after safely reactivating satellites whose
predicted load remains below the reactivation threshold over window $w$.
For each cell $c$, FreeRide estimates the additional egress opportunity:
\[
    \Delta C(c,t,w) =
    C_{\mathrm{egress}}(c,t;G_R(t,w)) -
    C_{\mathrm{egress}}(c,t;G_0(t)).
\]
A positive $\Delta C$ indicates that reactivation creates new or better paths
from cell $c$ to one or more ground stations.  FreeRide uses such windows to
drain custody queues.

As shown in Figure~\ref{fig:reactivation-placement-clock}, FreeRide distinguishes two reactivation cases.  In the first case, the EO
satellite's pass already intersects a reactivation-available region.  The same
cell can then serve as both the input cell and the drain cell: urgent data is
sent immediately, and FreeRide can admit additional bulk data because the
reactivated region has substantially more ground-station egress.  In this case,
cell custody is short-lived and mainly acts as a buffer that converts a favorable
local-time pass into more delivered bytes.

In the second case, the EO satellite does not pass through a reactivation region.
FreeRide deposits bulk data into a reachable residual custody cell to await its reactivation-available local-time window.  This wait is bounded by sun-synchronous orbit regularity and each cell's daily local-time cycle.  If the reactivation window length is $W$ hours, a single cell may wait as long as
$24-W$ hours after just missing the window.  However, a sun-synchronous orbit
provides two local-time branches separated by roughly 12 hours.  By choosing
between feasible custody opportunities on the two branches, the worst-case
forward wait to the next reactivation window is reduced to  $ T_{\mathrm{wait}}^{\max} \le 12 - W.$
For the 02:00--06:00 local-time reactivation window used in FreeRide ($W=4$),
the worst-case wait is therefore at most 8 hours.  This is the key reason for
making custody cell selection reactivation-aware: even when an EO satellite does
not directly traverse the reactivated region, it can place bulk data in a
reachable residual cell that will become drainable within a bounded time.

The scheduler follows a strict priority order.  First, urgent data is scheduled
by earliest deadline and path quality.  Second, when the pass intersects a
reactivation-available cell, FreeRide admits and drains additional bulk data as
long as aggregate satellite and ground-station budgets remain available.  Third,
for non-reactivated custody cells, FreeRide prioritizes queues with small
$T_{\mathrm{wait}}$ and large $\Delta C$, so that custody data is drained as soon
as the cell enters the reactivation window.  Finally, remaining capacity is used
for ordinary bulk backlog reduction.  This priority rule matches the design
goal: reactivation should not merely make the topology look better; it should
translate into measurable delivered bytes.

\subsubsection{Capacity accounting.}
FreeRide accounts for capacity at three
levels.  First, the path-level service model from Section~\ref{sec:link}
bounds the service available to a flow $f$: $x_f(t) \le S_f(t).$
Second, each communication satellite has an aggregate forwarding/downlink budget:
  $ \sum_{f: s \in P_f(t)} x_f(t)
    \le C^{\mathrm{agg}}_s(t)\Delta t .$
For Starlink V2 Mini, we model $C^{\mathrm{agg}}_s$ as an aggregate satellite
capacity rather than as the rate of a single satellite-to-ground-station link.
Third, each ground station $g$ has a finite receive budget:
    $\sum_{f: g_f(t)=g} x_f(t)
    \le C_g(t)\Delta t.$
These constraints distinguish FreeRide from path-selection-only designs.  A
path may look good in isolation, but it is useful only if its satellites and
ground station still have remaining aggregate capacity after urgent and custody
traffic are jointly scheduled.

By binding data to stable custody cells rather than to fast-moving satellites or
image acquisition locations, FreeRide turns satellite mobility into a local
custody-maintenance problem, while preserving the ability to drain large
backlogs through limited ground-station capacity.

\section{Experiments and Evaluation}
\label{sec:evaluation}

We evaluate FreeRide as a residual-service design rather than as a prediction of
one operator's private network.  The evaluation uses real Starlink constellation
TLEs~\cite{Space-Track}, public ground-station locations~\cite{starlinkinsider_gateway_locations_2025}, population-derived
demand~\cite{worldpop_tatem2017}, public traffic measurements~\cite{cloudflare_radar_as14593}, reconstructed ISL and GSL connectivity, and EO
workload replay.  At each epoch, we propagate satellite positions, infer
plane/slot structure for the dense orbital core, and reconstruct primary ISLs
with up to two intra-plane and two inter-plane links per satellite; cross-shell
links are added when available, and random ISL failures are injected to reflect
operational churn.

Following \S\ref{sec:ResidualCapacity}, we assign Earth population grids to linkable satellites to
construct a time-varying primary-demand trace.  FreeRide then applies its
residual-admission rule to obtain the graph available to EO traffic. The
experiments share constellation, load, ground-station, and EO workload inputs
across their respective models. We repeat routing and custody at 00:00, 06:00,
12:00, and 18:00 UTC on March 1, 2025, and at 12:00 UTC on March 8 and April 1,
using each date's historical TLEs and unchanged experimental settings.
Our goal is to answer four questions: whether residual contacts can be selected
safely, whether load-aware residual routing improves service over conventional
route policies, whether cell custody survives LEO churn and storage pressure,
and whether these mechanisms improve end-to-end EO delivery.

\textit{Evaluation scope.}
\textbf{(i) Trace-grounded evidence.} Real historical Starlink TLEs ground our
evaluation of link selection, trajectory-driven residual routing, and cell-level
custody under satellite churn. Representative container experiments measure
handoff execution and backend overhead.
\textbf{(ii) Modeled operating conditions.} Population-derived demand,
reconstructed ISL/GSL connectivity, and assumed residual-capacity budgets support
mechanism evaluation and aggregate EO-delivery replay.
\textbf{(iii) Operator-level validation.} Verifying primary-service isolation
and on-orbit performance requires private operator telemetry and constellation
deployment access beyond the scope of this study.

\subsection{Evaluation of Link Selection}

We evaluate the link-selection design in \S3.1.
We begin with the distance and relative-velocity based link
selector used by prior work~\cite{ssu_starlink_space_user}, and
evaluate the additional spatiotemporal filters that FreeRide applies on
top: temporal robustness, time-window reactivation, and fragment-aware
valuation.

\begin{figure}[!tbp]
    \centering
    \includegraphics[trim=0bp 5.4bp 0bp 4.4bp,clip,width=0.75\linewidth]{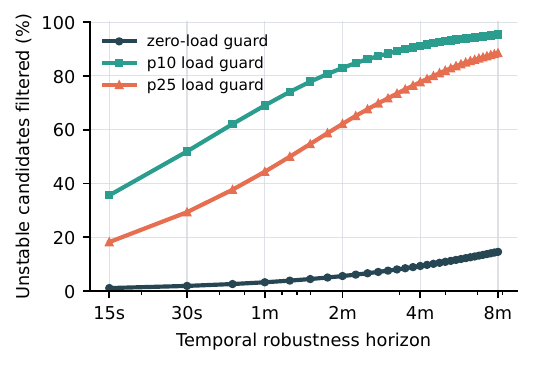}

    \caption{Temporal link quality filtering.}

    \label{fig:temporal-admission-risk}
\end{figure}

FreeRide first improves EO attachment by ranking each geometrically feasible EO--communication link not only by distance and relative velocity, but also by the temporal quality of the serving communication node. Even before considering load, the physical EO--communication contact is short-lived: the nearest-distance selector yields an average contact duration of 25.4\,s, while relative-velocity-aware selectors extend the average contact to 48.2--83.2\,s.  These contact times define the time scale
over which load stability matters.  A link whose serving node remains below the
admission threshold throughout this window is more valuable than a link that is
only instantaneously admissible.

Figure~\ref{fig:temporal-admission-risk} illustrates the discriminative power the temporal filter adds to link selection.  For strict zero-load admission, FreeRide filters candidates that are currently zero-load but become non-zero within the robustness horizon.  Even this strict rule exposes useful selection signal: the filter removes 1.1\% of candidates within 15\,s, 1.9\% within 30\,s, 5.6\% within 2\,min, and 14.6\% within 8\,min. These candidates would look equally admissible to a snapshot-only selector, but FreeRide avoids them before assigning EO traffic.
The benefit grows substantially when the selector is allowed to consider conservative low-load nodes alongside exact zero-load nodes.  We define usable low-load candidates using population-load thresholds derived from
the positive-load distribution.  Under a p25 usable-load threshold, FreeRide's temporal filter removes 18.2\% of instantaneously admissible candidates within 15\,s, 29.3\% within 30\,s, 62.2\% within 2\,min, and 88.5\% within 8\,min. Under the stricter p10 threshold, the corresponding filtering rates are 35.6\%, 51.9\%, 83.0\%, and 95.4\%.  Thus, temporal robustness lets the controller safely exploit a larger candidate set by ensuring chosen serving nodes remain admissible over the contact-relevant horizon.

Beyond temporal filtering, FreeRide also benefits from using the broader
spatiotemporal context of each candidate link.  Time-window reactivation
temporarily admits satellites whose footprints fall into predictable
low-traffic night-time windows.  In our trace, these reactivated satellites
equal 46.4\% of the strict zero-load pool, and after removing overlap with
already idle satellites, the effective admissible pool still grows by 29.8\%.
The benefit is even clearer at the ground egress side: admissible satellites
with direct GSL visibility increase from 11.2 to 62.7 on average, a
6.3$\times$ mean gain, with a p90 gain of 8.6$\times$ and a maximum gain of
17.7$\times$.  This added capacity is most useful when the controller also
reasons about topology.  With 10-degree geographic cells, strict zero-load
filtering yields 265.7 zero-load cells on average, but only 125.5 of them can
reach a ground-station-capable residual fragment.  After reactivation-aware
admission, the number of effective zero-load cells rises to 323.7, and 260.5 of
them become GS-reachable.  Fragment-aware link valuation further improves
effective link usefulness by 8.25\% by deprioritizing locally idle candidates
that sit in weak or poorly egressed fragments.
Together, these results show that FreeRide's link selector gains not
from any single static rule, but from combining geometry, temporal load
stability, reactivation windows, and fragment quality into one
admission decision.

\subsection{Evaluation of Residual Routing}
\label{sec:usage-eval}

We evaluate residual routing (\S\ref{sec:usage}) on 600 matched source--ground-station
tasks across six starts on three TLE dates. The policy comparison, ablations,
and each parameter setting use this same task set; within each setting,
policies share trajectories, demand, and service parameters. Every 15 seconds, FreeRide refreshes up to ten
admissible realizations, retains the current one while admissible, and ranks
expected service over the remaining delivery window (75 seconds by default).
Selected intents are replayed using the persistence, exposure, and egress
factors in \S\ref{sec:usage}. A 96~Gbps satellite-to-ground capacity anchor and
$\eta_{\mathrm{sys}}=0.5$ define the usable EO service rate. We measure the first
useful result at 1~GB and continuity at 27~GB per slice, or 30\% of ideal service.

We compare against \textbf{Shortest}, which minimizes propagation delay among
initial candidates; \textbf{Geo-greedy}, which follows geographic progress and
switches locally after service degrades; \textbf{Reactive}, which responds to
degradation by selecting the best observed-service candidate; and \textbf{Random}, which samples 100
admissible realizations per task. \textbf{TinyLEO-Geo} instantiates TinyLEO's
geographic segment routing, anycast, link-stability preference, and local
recovery on the same residual topology~\cite{tinyleo}.

\begin{figure}[!tbp]
  \centering
  \includegraphics[width=0.98\linewidth]{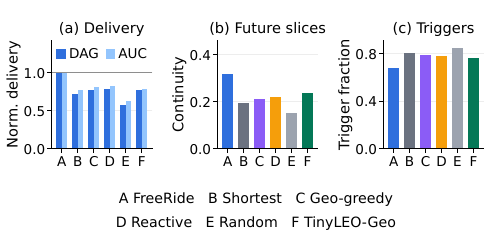}

  \caption{Routing performance across 600 matched tasks.}
  \label{fig:usage-policy-overview}
\end{figure}

\textit{Does load-aware residual routing improve delivered service?}
Figure~\ref{fig:usage-policy-overview} shows that FreeRide achieves 11.27~Gbps
mean deadline-aware goodput (DAG) and 69.77~GB delivery AUC, exceeding the
strongest reference, Reactive, by 27.28\% and 21.41\%. Against TinyLEO-Geo's
8.74~Gbps and 54.71~GB, the gains are 28.94\% and 27.53\%; DAG also improves
38.18\% over Shortest. Random loses 42\% of DAG and 38\% of AUC.
Continuity reaches 31.80\%, versus Reactive's 21.83\% and TinyLEO-Geo's
23.80\%; the below-threshold trigger fraction falls from Reactive's 78.17\%
to 68.20\%. Median first-useful latency among successful tasks remains near
15 seconds; the main benefit is sustained delivery. DAG gains remain positive
at every start: 18.31--37.92\% over TinyLEO-Geo and 7.18--63.58\% over Shortest.

\begin{figure}[!tbp]
  \centering
  \includegraphics[width=0.98\linewidth]{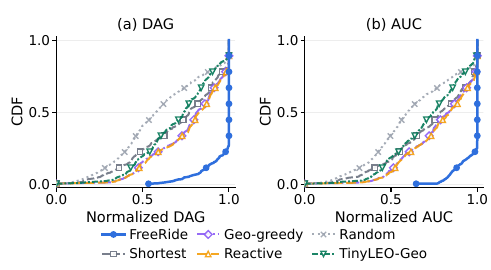}

  \caption{Service relative to each task's best observed result.}
  \label{fig:usage-efficiency-cdf}
\end{figure}

\textit{Is the gain only from a few favorable sources?}
Figure~\ref{fig:usage-efficiency-cdf} normalizes each task's DAG/AUC by its best
observed value across all policies and Random trials; all-zero tasks have
undefined ratios. FreeRide averages 0.965/0.973, with 25th-percentile DAG of
0.994 versus 0.511, 0.626, 0.635, 0.414, and 0.559 for Shortest, Geo-greedy,
Reactive, Random, and TinyLEO-Geo. The gain is therefore not confined to a
few high-service sources: FreeRide also matches or exceeds TinyLEO-Geo's DAG
in 97.8\% of tasks.

\begin{figure}[!tbp]
  \centering
  \includegraphics[width=0.98\linewidth]{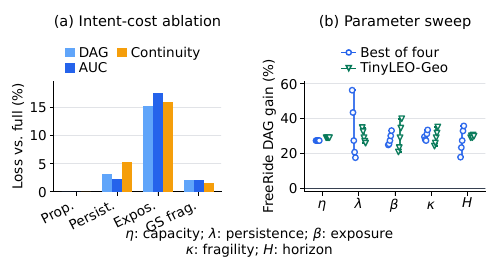}

  \caption{Route-intent ablation and sensitivity.
  Panel (b) compares with the
  best of the four reference policies and TinyLEO-Geo.}
  \label{fig:usage-mechanism-robustness}
\end{figure}

\textit{Which routing signals matter?}
Figure~\ref{fig:usage-mechanism-robustness}(a) removes one scoring factor at a
time during selection while retaining the full delivery model. Exposure has
the largest effect: removing it reduces DAG, AUC, and continuity by 15.15\%,
17.51\%, and 15.93\%. Removing persistence reduces DAG/AUC by 3.12\%/2.30\%,
and removing GS fragility by 2.10\%/2.04\%; continuity falls by 5.24\% and
1.57\%, respectively. Propagation removal leaves DAG/AUC unchanged, consistent
with its role in first-useful latency rather than service volume.
Figure~\ref{fig:usage-mechanism-robustness}(b)
varies capacity scaling, persistence decay, exposure strength, fragility
penalty, and future-horizon length across 21 settings. FreeRide improves mean
DAG and AUC over TinyLEO-Geo by 20.8--39.8\% and 18.9--39.6\%, respectively.
Against the best of the four reference policies, the corresponding gains are
17.5--56.2\% and 16.1--36.6\%. Thus, the benefit persists across operating
assumptions rather than depending on a single tuned constant.

\subsection{Cell Custody Under LEO Churn}
\label{sec:cell-custody-eval}

To evaluate whether FreeRide can preserve bulk EO data inside a logical cell,
we build a single-cell custody replay from the same Starlink topology pipeline. We regenerate a short
high-resolution trace rather than a day-long trace: satellite positions and cell
memberships are sampled at 1-second granularity for a 12-minute window, with
population-derived zero-load labels refreshed every 15 seconds and a fixed
ground-station catalog. Cells are defined on a $10^{\circ}\times10^{\circ}$ latitude-longitude grid. To stress custody rather
than immediate downlink, we exclude cells that already have direct GSL drain
capacity and evaluate conservative residual cells whose data must be held locally
or shifted to a neighbor.

\textit{Container-backed satellite agents.}
Each custodian in the selected cell is represented by a satellite-agent container with 2 vCPUs, 4~GB memory, and a 100~GB default storage budget, with data split into 5~GB custody chunks. The Docker emulator uses Ubuntu~22.04 containers and transfers scaled payloads between agents. This ensures the control path, storage path, and handoff RPCs execute via real processes rather than analytical constants. For the wider cell sweep, we combine this measured container backend time with the modeled ISL serialization delay (over a 200~Gbps optical link) and the distance-computed propagation delay. Thus, handoff time sums backend, serialization, and propagation components.

\textit{Workload.}
The default injected bundle is 914.4~GB.  This corresponds to an EO satellite
holding a 76.2~s contact to the communication constellation at 96~Gbps aggregate
input rate.  In this experiment the full bundle is treated as bulk data, so the
reported survival directly measures custody rather than priority drain.  A
handoff attempt is issued when a satellite that stores at least one chunk will
leave the cell within the 30~s handoff lead time.  The handoff succeeds only if
all chunks assigned to that custodian are copied to replacement custodians that
remain in the cell and the controller updates the ownership metadata before
the original custodian exits.

\begin{figure}[!tbp]
  \centering

  \begin{subfigure}[t]{0.48\linewidth}
    \centering
    \includegraphics[trim=0bp 2.9bp 0bp 5.9bp,clip,width=\linewidth]{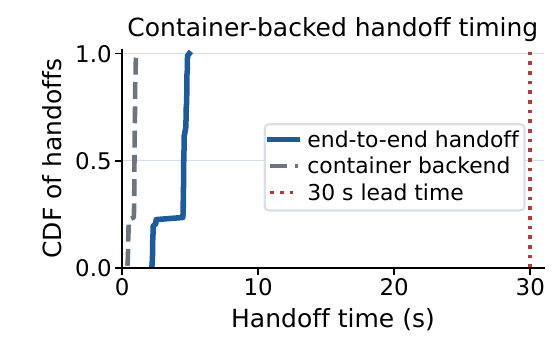}
    \caption{Handoff completion time}
    \label{fig:custody-handoff-timing}
  \end{subfigure}
  \hfill
  \begin{subfigure}[t]{0.48\linewidth}
    \centering
    \includegraphics[trim=0bp 2.9bp 0bp 5.9bp,clip,width=\linewidth]{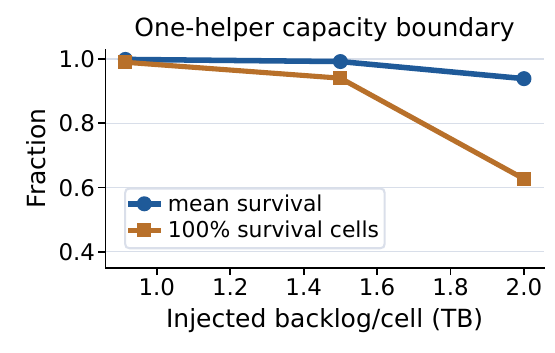}
    \caption{Custody survival rate}
    \label{fig:custody-workload-stress}
  \end{subfigure}
  \begin{subfigure}[t]{0.48\linewidth}
    \centering
    \includegraphics[trim=0bp 2.9bp 0bp 5.9bp,clip,width=\linewidth]{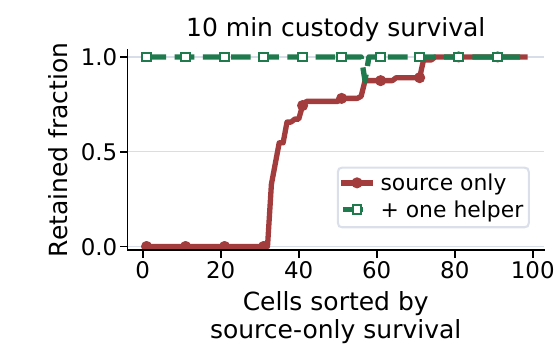}
    \caption{Custody survival across cells}
    \label{fig:custody-survival-across-cells}
  \end{subfigure}
  \hfill
  \begin{subfigure}[t]{0.48\linewidth}
    \centering
    \includegraphics[trim=0bp 2.9bp 0bp 5.9bp,clip,width=\linewidth]{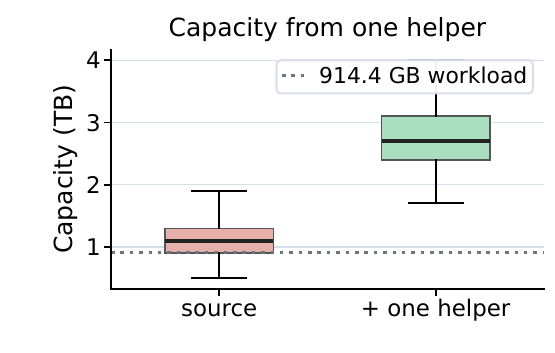}
    \caption{Initial capacity across cells}
    \label{fig:custody-initial-capacity}
  \end{subfigure}

  \caption{Cell-custody replay results.}
  \label{fig:custody-replay-results}
\end{figure}

\textit{Is handoff timing the bottleneck?}
Figure~\ref{fig:custody-handoff-timing} shows the handoff time distribution in a Docker-backed replay of a representative custody cell. Starting with 20 satellite agents, the cell receives 183 logical chunks and triggers 102 handoff attempts during the 10-minute window. All 102 attempts succeed with zero chunk loss. The mean measured backend time is 0.84~s; including ISL serialization and optical propagation, the maximum modeled handoff time is 4.86~s---well below the 30~s lead time. This indicates that for these chunk sizes and link capacities, the limiting factor is not the system's reaction speed to LEO churn, but rather the cell's storage-bearing satellite capacity to accept data.

\textit{Can one helper absorb storage pressure?}
We next expand the replay across 98 candidate source cells. The source-only case stores data only in the cell admitting the EO bundle. The helper case permits exactly one adjacent cell to receive overflow through ISLs; this is
intentionally weaker than flooding all one-hop neighbors and reflects the
operational assumption that a nearby residual cell may be available, but the entire
neighborhood should not be reserved for one source.  Figure~\ref{fig:custody-survival-across-cells}
plots the retained fraction of the default 914.4~GB bundle, counting cells that
cannot admit the initial bundle as zero survival.  With source-only custody,
only 24 of 98 cells retain the full bundle and the mean effective survival is
58.2\%.  With one helper cell, 97 of 98 cells retain the full bundle and the
mean effective survival rises to 99.87\%.  Figure~\ref{fig:custody-initial-capacity}
explains the difference: the median initial capacity increases from 1.1~TB in
the source cell alone to 2.7~TB with one helper, a 2.38$\times$ increase.  The source-only zero-survival points are therefore admission failures from insufficient local storage at injection, not handoff failures.
Across the six windows, source-only custody admits 372 of 544 cell--time cases,
whereas one-helper custody admits all 544 and preserves the complete bundle in
539. Mean retention under one-helper custody ranges from 99.11\% to 100\%
across the ten-minute windows.

\begin{figure}[!tbp]
  \centering
  \includegraphics[trim=0bp 2.9bp 0bp 6.9bp,clip,width=0.8\linewidth]{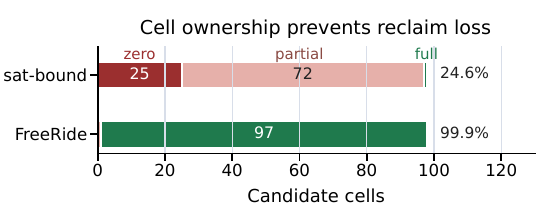}

  \caption{Cell-centric versus satellite-bound custody.}
  \label{fig:node-centric-custody}
\end{figure}

\textit{Does cell ownership matter?}
We compare FreeRide with a satellite-bound custody baseline that resembles
node-centric DTN custody: the same bulk bundle is assigned to the initial
receiver satellites, chunks move with those satellites, and the system performs
no logical cell handoff.
Figure~\ref{fig:node-centric-custody} shows that this simple change breaks
custody.  Across the same 98 candidate cells, satellite-bound custody retains
only 24.6\% of the bundle on average and 17.2\% at the median; 25 cells retain
nothing and only one cell preserves the full bundle.  FreeRide's cell-centric
custody retains 99.87\% on average and preserves the full bundle in 97 cells.
Across the six windows, satellite-bound custody retains only 24.64--34.32\%
of the bundle on average.
Thus, the handoff loop is not incidental overhead: it is what converts a
reclaimable moving satellite into a stable geographic custody service.

\textit{Where is the capacity boundary?}
Finally, we increase the injected bulk volume while keeping the same per-satellite
storage budget and one-helper policy.  Figure~\ref{fig:custody-workload-stress}
shows that the default 914.4~GB workload is within the stable operating region:
97 of 98 cells preserve the entire bundle.  At 1.5~TB, 63 of 67 evaluated cells
still achieve full survival and the mean retained fraction remains 99.2\%.
At 2~TB, the system begins to show the intended failure mode: only 42 of 67
cells retain the entire bundle and the mean retained fraction drops to 93.9\%.
These failures occur when the injected backlog approaches the available storage
capacity of the source-helper pair. For the default 914.4~GB bundle at the
original start, even at 50~Gbps one-helper custody preserves the complete bundle
in 97 of 98 cells, with 99.62\% mean retention. The lower
tested rates of 20 and 10~Gbps enter a transfer-limited regime under the fixed
handoff window. Together, the timing and capacity results
support the central feasibility claim for Section~\ref{sec:cell-custody}:
FreeRide cell custody can run under realistic LEO churn when cell density and
storage budget are sufficient; at the baseline 200~Gbps setting, its dominant
boundary is storage pressure rather than handoff timing.

\subsection{End-to-End EO Data Delivery}
\label{sec:end-to-end-eval}

We now ask the end-to-end question: after a day of sensing, how much data remains trapped on the observation satellites, and how quickly do urgent and bulk products reach the ground?
We evaluate a 100-satellite EO constellation in which each satellite generates
500~GB per day.  5\% of the stream is marked urgent by acquisition
metadata, while the remaining 95\% is bulk data.
We report the resulting capture-to-ground latency, EO-side backlog, and communication-side custody backlog after a full day of EO data generation.

\begin{figure}[!tbp]
  \centering
  \includegraphics[trim=0bp 8.9bp 0bp 12.4bp,clip,width=0.98\linewidth]{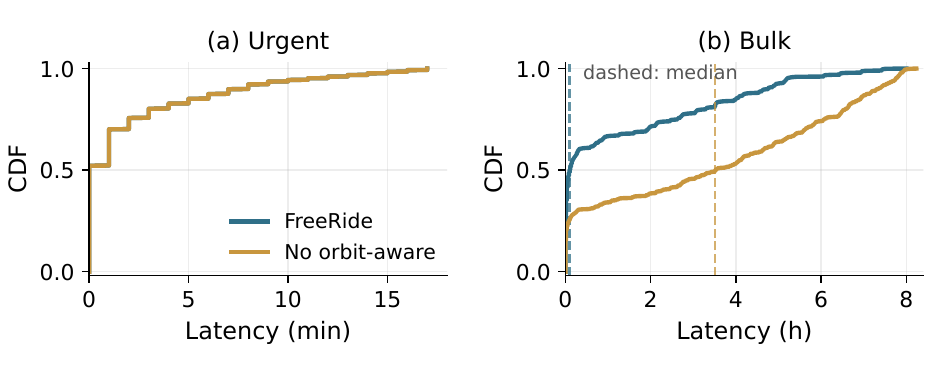}

  \caption{End-to-end delivery latency.}
  \label{fig:end-to-end-latency}
\end{figure}

\textit{Does orbit-aware placement matter?}
Figure~\ref{fig:end-to-end-latency} compares FreeRide against an otherwise
identical variant that does not use orbit-aware bulk placement.  Both designs
protect urgent data: urgent traffic is never sent into a long-wait custody
region, and its 90th-percentile capture-to-ground latency is 8~minutes.  The
difference appears in the bulk stream.  FreeRide exploits the predictable
two-sided structure of sun-synchronous EO orbits: if an EO track crosses a
reactivation region, it shifts more bulk traffic to that side; otherwise it
uses the side whose waiting time to reactivation is shorter.  This simple
placement choice reduces median bulk latency from 3.52~hours to 0.10~hours and
reduces 90th-percentile bulk latency from 7.35~hours to 4.75~hours.  It also
cuts communication-side custody backlog at the 24-hour generation boundary
from 6.69~TB to 2.57~TB.  Thus, the gain is not an artifact of prioritizing
urgent packets: orbit-aware placement directly shortens the lifetime of the
large non-urgent stream inside the communication constellation.

\begin{figure}[!tbp]
  \centering
  \includegraphics[trim=0bp 4bp 0bp 25bp,clip,width=0.98\linewidth]{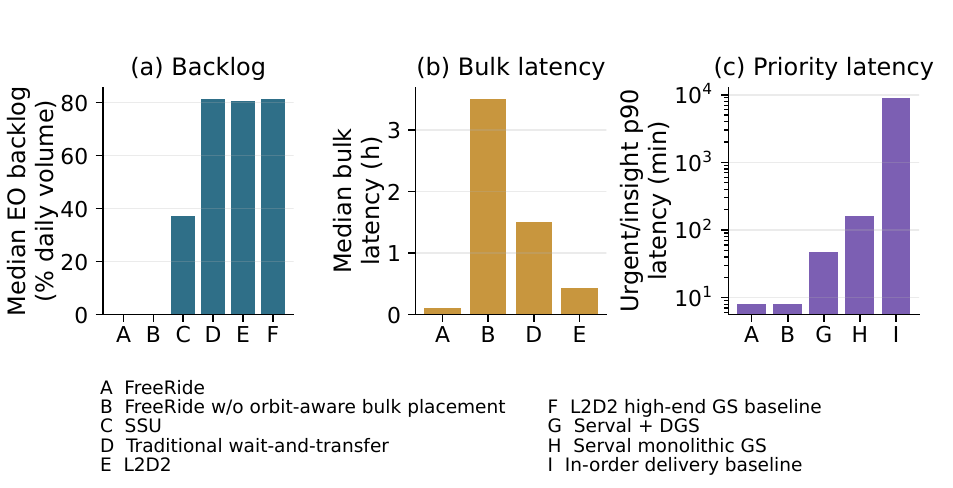}

  \caption{End-to-end comparison with prior works.}
  \label{fig:end-to-end-external}
\end{figure}

\textit{How does FreeRide compare with prior EO downlink designs?}
Figure~\ref{fig:end-to-end-external} positions FreeRide against three
related alternatives.  Because these systems make different architectural
choices, we use the comparison to clarify the design space; the causal evidence
for FreeRide's mechanisms comes from the internal baselines and ablations above.
SSU uses Starlink as a space-user relay and
reports 63.3\% daily delivery and 186~GB median backlog under the same
500~GB/day/satellite workload~\cite{ssu_starlink_space_user}.  L2D2 expands
ground infrastructure and reports 3.4~GB median and 7.2~GB 90th-percentile
backlog under a 100~GB/day/satellite workload~\cite{L2D2}; to compare at
500~GB/day/satellite without granting it five times more downlink capacity, we
preserve its absolute delivered volume and plot the resulting backlog.  Serval
targets a complementary point in the design space: it computes high-priority
insights onboard and sends only those insights to the ground~\cite{295557}.
FreeRide is different: it keeps the raw EO data stream intact, uses the
communication constellation as a custody-and-egress fabric, and still delivers
urgent data with an 8-minute 90th-percentile latency.  Across the full
500~GB/day/satellite stream, FreeRide delivers essentially all generated data
within the replay horizon and leaves only 1.14~GB per EO satellite at the
24-hour generation boundary, while maintaining far lower backlog than
store-and-forward, SSU-style relay scheduling, or a capacity-preserving
extrapolation of distributed ground-station downlink.

\begin{figure}[!tbp]
  \centering
  \includegraphics[width=0.98\linewidth]{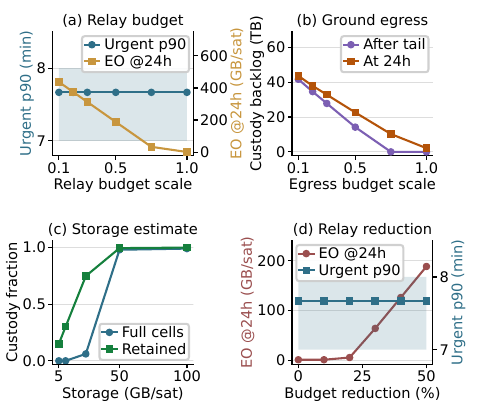}

  \caption{End-to-end failure envelope. Panels (a), (b), and (d) show means and
  min--max ranges over three seeds; (c) shows a storage-scaling estimate.}
  \label{fig:end-to-end-failure-envelope}
\end{figure}

\textit{Where does FreeRide fail?}
Figure~\ref{fig:end-to-end-failure-envelope} sweeps four stress knobs around
the same 100-satellite workload. We repeat the relay, egress, and relay-budget
reduction sweeps with three seeds. Here residual relay capacity is not the
physical Starlink link rate; it is the operator-exposed, preemptible
secondary-service budget available for EO admission and residual forwarding.
When this budget falls below roughly 0.75$\times$, urgent tail latency remains
protected while EO-side backlog rises, showing that FreeRide sheds pressure
onto bulk admission before sacrificing priority delivery. Across three seeds,
halving the relay budget still delivers 80.39\% of generated data by 32~h while
all generated urgent bytes meet the 60-minute deadline; EO-side backlog at
24~h rises to 188.17~GB per satellite. GSL egress scarcity
creates a different failure mode: EO data still
enters custody, but bulk data remains queued in the communication constellation
until enough drain capacity appears. With the relay budget held fixed, reducing
the egress budget to 0.75$\times$ still delivers the full 50~TB workload by
32~h in all three runs. Storage has the sharpest custody
boundary: with one helper cell, 25~GB/satellite retains most bytes but rarely
preserves the entire injected bundle, while 50~GB/satellite raises full-bundle
survival to 98\%. Finally, we model reduced residual availability by scaling
the exposed relay budget to $(1-\epsilon)\hat{B}$. Primary-service protection
is an operator-enforcement requirement; the replay quantifies the resulting
impact on EO delivery and backlog. This failure envelope supports the intended
interpretation of FreeRide: it is a residual-service design with explicit
operator-controlled failure boundaries, not a free-capacity assumption.

\section{Related Work}
\textbf{Earth observation data downlink.}
Traditional EO systems rely on store-and-forward downlink: satellites
buffer imagery onboard until they pass over a compatible ground station.
Industry systems such as Planet's Dove constellation have pushed small-satellite
radios toward Gbps-class downlink rates~\cite{devaraj2017dove,devaraj2019planet},
while commercial ground-station services increase
the number of contact opportunities~\cite{aws_ground_station,azure_orbital,
leafspace_leafline,riesing2017portable}.  Research works as DGS and L2D2 improve low-latency downlink by making more ground contacts available~\cite{10.1145/3422604.3425926,L2D2}; other
work studies how to transmit satellite traffic through space and time when
ground contacts are congested~\cite{10.1145/3570361.3592521}.  FreeRide is
orthogonal to these efforts.  Rather than adding EO-specific ground
capacity or optimizing private downlink contacts, it studies a
primary-first residual-service interface where communication constellations offer preemptible relay and custody opportunities.

\textbf{On-orbit computing for near-real-time EO.}
Orbital edge computing frames nanosatellite constellations as a new computer system
class~\cite{denby2020orbital}; Serval uses query bifurcation to compute and
return high-priority EO insights quickly~\cite{295557}; and recent space-cloud
and remote-sensing proposals envision LEO constellations equipped with
distributed AI or cloud-style computing resources~\cite{li2023cloudai,
wang2025onorbit_intelligent}.  These systems are compelling when the mission
can be expressed as a query or when derived insights are sufficient.  FreeRide
targets a complementary regime.  It does not require communication
satellites to run EO inference or discard the raw imagery.  Urgent data is
prioritized for fast egress, while the larger bulk stream is preserved through
cell custody and drained when communication-side capacity becomes favorable.

\textbf{LEO networking, measurement, and routing.}
Recent measurements have characterized Starlink performance, scheduling, and
connectivity~\cite{michel2022first,
kassem2022browser,garcia2023multi,tanveer2023making,zhao2024lens,
izhikevich2024democratizing,raman2023dissecting}.  Other work analyzes ISL
availability and the operational structure of mega-constellations, including
Starlink's ISLs and autonomous constellation management~\cite{chaudhry2021laser,
li2023networking}.  At the routing layer, SHORT shows that geographic hierarchy
can stabilize routing in LEO networks~\cite{short_mobicom24}, while
TinyLEO studies how a smaller constellation can satisfy global demands through
demand-aware design and geographic segment routing~\cite{tinyleo}.
Section~\ref{sec:usage-eval} compares with TinyLEO-Geo on the same residual
topology. FreeRide borrows the
spirit of geographic stability but applies it to a different problem: after
primary traffic is admitted, the remaining topology is a residual, fragmented,
and time-varying substrate.  FreeRide therefore selects paths and custody cells
according to residual capacity, persistence, reactivation windows, and
ground-egress availability rather than shortest path alone.

\section{Conclusion}
This paper presents FreeRide, a data-delivery framework that turns the spatial
and temporal mismatch in communication mega-constellations into useful EO
transport capacity.  FreeRide admits EO traffic only on residual contacts,
selects load-aware route intents over the resulting fragmented graph, and
preserves bulk imagery through cell-level custody until ground egress becomes
favorable.  Across trace-driven experiments, FreeRide shows that a
conservative residual LEO service can support near-real-time urgent delivery
while also draining the raw EO stream with little EO-side backlog.  More
broadly, FreeRide suggests that future LEO networks can expose operator-controlled relay and custody services for data-intensive space applications without relegating them to ordinary best-effort traffic.

\FloatBarrier
\bibliographystyle{plain}
\bibliography{references}
\end{document}